\documentclass[pdflatex,sn-mathphys-ay]{sn-jnl}

\usepackage{lmodern}\usepackage{graphicx}%
\usepackage{amsmath,amssymb,amsfonts}%
\usepackage{booktabs}%
\usepackage{longtable,array,calc}%
\usepackage{xcolor}%
\newcommand{\tightlist}{\setlength{\itemsep}{0pt}\setlength{\parskip}{0pt}}
\begin{document}

\title[Bounding faults revealed by further testing effort]{Bounding the expected number of faults revealed by further testing effort: likelihood-based enclosures for an NHPP reliability growth model}

\author*[1]{\fnm{Quyet-Thang} \sur{Huynh}}\email{thang.huynhquyet@hust.edu.vn}

\author[1]{\fnm{Ngoc-Toan} \sur{Nguyen}}

\affil*[1]{\orgdiv{School of Information and Communication Technology}, \orgname{Hanoi University of Science and Technology}, \orgaddress{\city{Hanoi}, \country{Vietnam}}}

\abstract{Testing-effort reliability growth models are used to predict how
many more faults a further block of testing will reveal. We show that,
in a nonhomogeneous Poisson process model with a saturating effort
clock, fault counts alone allow this expected number to take any value
strictly between zero and the expected number of remaining faults. Calibrated
effort measurements give a joint likelihood that constrains the effort
scale. We bound the target over a split-likelihood confidence set and
enclose both endpoints by interval branch and bound, so that the
reported interval stays valid when computation stops at a time budget.
A likelihood test removes low effort scales without losing feasible
parameters, and monotonicity turns the removed scales into a tighter
upper bound. In a paired study of 240 simulated datasets, we enabled scale contraction in one arm and disabled it in the other. Both arms reached
the prescribed endpoint tolerance on the same five datasets after
120 seconds (2.08\%); the primary outcome showed no improvement. Scale contraction reduced the mean maximum endpoint gap
by 17.271 expected faults at that time and by 40.566 after 800 splits. A retrospective normalization shows that the median gap remained 1.676 times the generating target with contraction.
In a separate retrospective decision analysis, verified feasible parameters placed the
target on both sides of each tested threshold in most undecided cases.
Numerical guarantees assume sound interval arithmetic. Coverage also
assumes the observation model and a parameter domain that contains the
true value.}



\maketitle

\section{Introduction}\label{introduction}

Test managers often ask how many more faults a further block of testing
will reveal. Testing-effort software reliability growth models address
this question by driving the fault-detection process with a cumulative
effort function~\citep{R12,R13,R14,R15,R16}. Fitted models of this kind
are then used to allocate test resources and to choose release times. A
single fitted value, however, says nothing about how far the answer could
move under other parameter values that fit the data comparably well.
\citet{R17} address parameter uncertainty in test-time
allocation through interval-valued AMSAA/Crow parameters. In this paper
the uncertainty set is defined by the likelihood of the observed data.

A structural problem arises before any numerical question. In the
nonhomogeneous Poisson process (NHPP) model studied here, fault counts
determine the count law but not the physical scale of the effort
clock. Section 3.3 shows that, for fixed count-model coordinates, the
expected number of additional faults produced by a fixed amount of
physical effort can take any value between zero and the expected number
of remaining faults. Fault counts alone therefore cannot say what a
further block of testing will deliver. Related scaling symmetries are
known in structural identifiability analysis~\citep{R18,R19}. We add
calibrated effort measurements to the count data, so that the joint
likelihood constrains the scale.

The target is then a bounded quantity: the set of expected additional
fault counts over a split-likelihood set~\citep{R7}, whose coverage
follows from the observation model. Computing the two endpoints of this
set is a constrained global optimization problem. A local optimizer can
return an interior value, and a branch-and-bound search stopped at a
time limit leaves part of the domain unresolved. We use interval
enclosure and set inversion~\citep{R10,R11}, together with confidence-set
projection~\citep{R8}, so that every reported interval contains the
whole likelihood-compatible range, including after a budget stop.

Interval bounds on the scale can be loose. A box can retain scales
down to zero, and the upper target bound then reverts to the
counts-only limit. We test a complete low-scale
strip against the joint count--effort likelihood and transfer any
excluded strip to the target through monotonicity. Section 2 and Appendix A discuss its relationship to established contractor and endpoint-optimization methods.

\subsection{Research questions}\label{research-questions}

RQ1. What can fault counts alone, and fault counts combined with
calibrated effort measurements, determine about the expected number of
additional faults revealed by a fixed block of testing effort?
(Sections 3.3 and 4)

RQ2. Under what conditions can a likelihood bound remove low effort
scales without losing feasible parameters, and when does the removal
tighten the upper bound on this target? (Section 5.4)

RQ3. Can both endpoints of the target range be enclosed so that the
reported interval remains valid when computation stops at a time
budget, and under which numerical conditions? (Sections 4--6)

RQ4. In a paired study on 240 simulated datasets, does the scale-strip
test increase tolerance attainment (primary outcome) and reduce endpoint
gaps (secondary outcomes), and at what computational cost? (Sections 7 and 8)

\subsection{Contributions and scope}\label{contributions-and-scope}

1. An identifiability result for the fixed-effort target. For fixed
count-model coordinates, fault counts allow the expected number of
additional faults to take any value between zero and the expected
number of remaining faults (Section 3.3). Calibrated effort measurements
constrain the effort scale through the joint likelihood.

2. A scale-strip test with a feasibility guarantee. Proposition 1 shows
that the test removes no feasible parameter and transfers a valid scale
cutoff to the target upper bound. Corollary 1 and analytical examples
identify when the cutoff helps and when it cannot (Section 5.4).

3. An endpoint enclosure that survives budget stops. Exact Gaussian
profiling reduces the search to five coordinates; outer bounds and
verified witnesses bracket both endpoints under an explicit numerical contract (Sections 4--6).

4. Paired evidence on benefit and cost. Both arms attain tolerance
on the same five of 240 simulated datasets at 120 seconds. Contraction
reduces the mean maximum endpoint gap by 17.271 expected faults
(Section 8). A retrospective analysis shows that most undecided
threshold decisions involve witness-confirmed ambiguity (Section 8.8).

\section{Related work}\label{related-work}

Testing-effort NHPP models combine a fault-detection rate with an
effort-consumption curve. The framework of \citet{R12} treats these
components separately. Subsequent work uses effort and coverage in
resource allocation, reliability prediction and release
decisions~\citep{R13,R14,R15,R16,R17}. We study uncertainty for
a fixed effort increment under a specified exposure-response law.

Scaling symmetries are a known source of structural
nonidentifiability~\citep{R18,R19}. A symmetry alone need not exhaust
all indistinguishable parameters; Appendix I.4 proves completeness for
the strictly positive model used here. The earlier audit of reliability
growth models~\citep{R9,S8} gives a likelihood-set projection argument
(its Proposition S4.2). We apply that idea to additional physical effort
and use calibrated effort measurements to restrict the scale.

Likelihood-constrained extremization of nonlinear targets is established
in profile-likelihood methods~\citep{R5,R6}. We use a split-likelihood
threshold~\citep{R7}, exact Gaussian scale profiling and
confidence-set projection~\citep{R8}. Interval set inversion and
branch and bound supply the inclusion principle for unresolved
regions~\citep{R10,R11}. Our contribution within this framework is a
model-specific likelihood bound on a low-scale strip and its transfer
to an outer target bound. The operation belongs to shaving and
contractor programming~\citep{R1,R2,R3,R4}; the eight-trial implementation
is one choice of filtering allowance. Appendix A compares its scope
with ACID, constrained endpoint optimization and verified feasible-point
search. The experiments compare variants of one solver; an external
contractor comparison remains open.

\section{Model, observations and
target}\label{model-observations-and-target}

\subsection{Count model and reduced
coordinates}\label{count-model-and-reduced-coordinates}

Let \(p > 0\) be known, with physical units and the time origin fixed.
The physical parameters \(A,c,r,\rho,s,\gamma\) are positive.
Let \(u\) denote cumulative physical effort and \(n(u)\) the mean
fault count in effort time. Following the testing-effort framework
of \citet{R12}, we specify a logistic-shaped detection rate and
an exponentially saturating effort clock:
\[
\frac{dn}{du}=\frac{c}{1+\rho\exp(-ru)}(A-pn),\qquad n(0)=0,
\qquad u(t)=\frac{s}{\gamma}(1-\exp(-\gamma t)).
\]
Here \(A\) sets the fault-content scale and \(p\) is a fixed positive
conversion factor, so \(A/p\) is the asymptotic mean in effort time.
The coefficient \(c\) scales the detection rate, \(r\) controls its
rise per unit effort, and dimensionless \(\rho\) controls the initial
rate relative to the limiting rate. The initial effort rate \(s\)
has units of effort per time; \(\gamma\) is its decay rate per time.
Integrating the equation and substituting the clock gives the reduced
coordinates

\[K = A/p,\quad\quad a = pcs,\quad\quad d = rs,\quad\quad\xi = (K,a,d,\rho,\gamma).\]

For \(t,z \geq 0\), define the normalized effort clock and exposure
function by

\[h_{\gamma}(t) = \frac{1 - e^{- \gamma t}}{\gamma},\quad\quad E_{\xi}(z) = \frac{a}{d}\log\frac{e^{dz} + \rho}{1 + \rho}.\]

The physical cumulative effort is \(sh_{\gamma}(t)\). The count process
is a nonhomogeneous Poisson process with cumulative mean

\[F_{\xi}(z) = K\left( 1 - e^{- E_{\xi}(z)} \right),\quad\quad m(t) = F_{\xi}\left( h_{\gamma}(t) \right).\]

The increasing logistic detection-rate factor can produce an S-shaped mean curve, depending on the parameters. The effort clock is distinct from that factor.
Thus the count mean depends on the five reduced coordinates \(\xi\). At
fixed \(\xi\), changing \(s\) changes the physical effort scale without
changing the count law, provided the corresponding physical parameters
\(c\) and \(r\) are adjusted as described in Section 3.3.

\subsection{Count and effort
observations}\label{count-and-effort-observations}

We distinguish three observation schemes. Under O1, the ideal mean is
known on an open interval, or the NHPP law is known. We use O1 to ask
what the counts can identify even with perfect information. The experiments
combine scheduled counts (O2) with calibrated effort
measurements (O3).

\textit{Scheduled counts (O2).}
Let \(0 = t_{0} < \cdots < t_{q} = T\). Counts over successive
intervals are independent, with

\[Y_{i} \sim Poisson\left( m\left( t_{i} \right) - m\left( t_{i - 1} \right) \right),\quad\quad i = 1,\ldots,q,\]

where \(Y_i\) counts the faults revealed between \(t_{i-1}\) and \(t_i\).
Independent thinning assigns each event to training or validation with
equal probability. The two resulting count arrays are independent.
Each likelihood uses half the original increment mean.

\textit{Calibrated effort measurements (O3).}
At known times \(\tau_j\), we observe

\[Z_{j} = sh_{\gamma}\left( \tau_{j} \right) + \varepsilon_{j},\quad\quad\varepsilon_{j} \sim N\left( 0,\sigma_{j}^{2} \right),\]

with known variances, unit calibration gain and zero offset.
Conditional on the parameter, the errors are mutually independent
and independent of the counts.

We split the effort data by observation time. In the evaluated design,
the measurements at 2.5 and 7.5 enter the training sample, and those
at 5 and 10 enter the validation sample. Applications to measured effort
data require justification of the calibration and error assumptions.

The count likelihood depends on \(\xi\) alone. At fixed \(\xi\), the
Gaussian effort log likelihood is quadratic in \(s\). This permits exact
scale profiling (Section 4) and whole-strip exclusion (Section 5) under
the same likelihood threshold.

\subsection{Fixed-effort target and scale
ambiguity}\label{fixed-effort-target-and-scale-ambiguity}

For fixed \(T,\eta > 0\), define

\begin{equation}\label{eq:target}
D_{\eta}(\xi,s) = F_{\xi}\left( h_{\gamma}(T) + \eta/s \right) - F_{\xi}\left( h_{\gamma}(T) \right).
\end{equation}

Here \(\eta\) is an additional amount of physical testing effort, held
fixed as \(s\) varies. The target is an expected additional fault count,
not the effort required to reach a prescribed reliability level. Its
interpretation assumes that the same exposure-response function applies
after the additional effort is supplied.

The target describes expected discovery, as distinct from failure-free reliability or a realized count.

The original effort clock has finite remaining capacity
\(se^{- \gamma T}/\gamma\). If \(\eta\) exceeds that capacity, it cannot be
supplied merely by waiting under the original clock. The target then
describes a changed effort schedule under the maintained
exposure-response assumption. Section 7 quantifies how often
the intervention interpretation is needed in the simulation.

With physical units and time origin fixed, the transformation

\[(A,c,r,\rho,s,\gamma) \mapsto (A,c/\kappa,r/\kappa,\rho,\kappa s,\gamma),\quad\quad\kappa > 0,\]

preserves \(K,a,d,\rho,\gamma\) and therefore the entire count law.
Within the strictly positive model, this orbit is complete when the ideal mean is known on an open interval (proof in Appendix I.4). This is structural identifiability, not finite-sample stability.

The target varies along the same orbit. Write \(z_{T} = h_{\gamma}(T)\)
and

\[R(\xi) = K - F_{\xi}\left( z_{T} \right) = Ke^{- E_{\xi}\left( z_{T} \right)} > 0.\]

Since

\[F_{\xi}'(z) = Ke^{- E_{\xi}(z)}\frac{ae^{dz}}{e^{dz} + \rho} > 0,\quad\quad\frac{\partial D_{\eta}(\xi,s)}{\partial s} = - \frac{\eta}{s^{2}}F_{\xi}'\left( z_{T} + \eta/s \right) < 0,\]

\(D_{\eta}(\xi,s)\) decreases continuously with \(s > 0\). Its limits are

\[\lim_{s \downarrow 0}D_{\eta}(\xi,s) = R(\xi),\quad\quad\lim_{s \rightarrow \infty}D_{\eta}(\xi,s) = 0.\]

Consequently, at fixed reduced coordinates, the exact counts-only target
range is \(\left( 0,R(\xi) \right)\); neither endpoint is attained at a
finite positive scale. Any threshold strictly inside this range admits
identical count laws with opposing target labels. For a test manager,
this means that a fitted count model cannot by itself say whether a
further block of testing will reveal more or fewer than a given number
of faults. Calibrated effort observations are needed for that question.

\begin{figure}[tbp]
\centering
\includegraphics[width=0.90\linewidth,keepaspectratio]{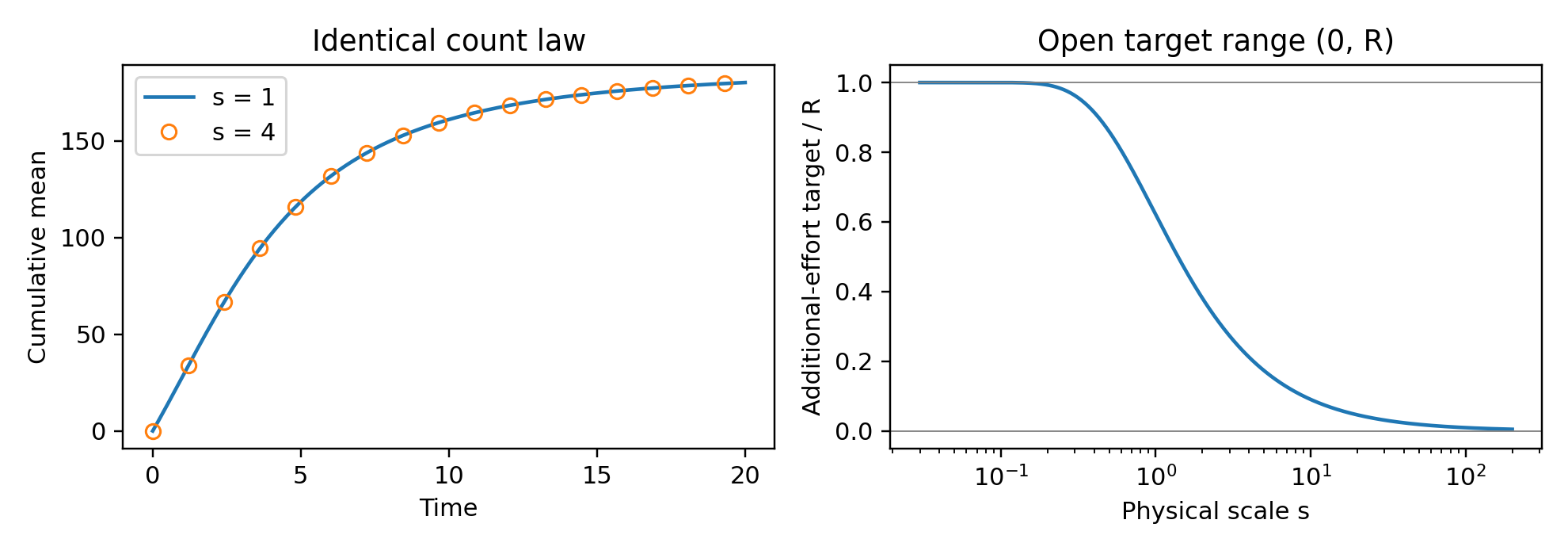}
\caption{A scale orbit preserves the count mean while changing the
expected additional fault count at a fixed testing effort. These are
analytic illustrations with fixed reduced coordinates, not experimental
estimates.}\label{fig:1}
\end{figure}

\subsection{From scale information to endpoint
enclosure}\label{from-scale-information-to-endpoint-enclosure}

The numerical task is to enclose the infimum and supremum of \(D_{\eta}\)
over the joint split-likelihood set within the stated search domain.
Effort observations constrain the scale through their Gaussian
likelihood, but a retained parameter box need not be feasible, and an
interval scale profile can remain loose. In particular, a scale
enclosure extending to zero retains the limiting upper value \(R(\xi)\)
even when sufficiently small positive scales can be excluded by a
stronger likelihood bound.

\section{Split-likelihood set and scale
reduction}\label{split-likelihood-set-and-scale-reduction}

The joint observation model in Section 3 supplies a likelihood
constraint on \((\xi,s)\). The Gaussian component gives the exact
feasible scales at each fixed \(\xi\), reducing the two endpoint
problems to five coordinates.

\subsection{Split-likelihood construction and target
coverage}\label{split-likelihood-construction-and-target-coverage}

Write \(\vartheta = (\xi,s)\), and let \(\widehat{\vartheta}\) be any
valid parameter estimate computed using the training data alone. For the
validation counts, define

\[\mu_{i}(\xi) = \frac{1}{2}\left\lbrack F_{\xi}(h_{\gamma}\left( t_{i} \right)) - F_{\xi}(h_{\gamma}\left( t_{i - 1} \right)) \right\rbrack.\]

Here \(Y_{i}^{v}\) denotes the validation count obtained by thinning the
original increment. Let \(\mathcal{V}_{z}\) index the effort
measurements assigned to validation. Up to constants common to all
parameter values, the validation log likelihood is

\[\ell_{v}(\xi,s) = \ell_{y}(\xi) + \ell_{z}(\xi,s),\]

\[\ell_{y}(\xi) = \sum_{i}^{}\left\lbrack Y_{i}^{v}\log\mu_{i}(\xi) - \mu_{i}(\xi) \right\rbrack,\quad\quad\ell_{z}(\xi,s) = - \frac{1}{2}\sum_{j \in \mathcal{V}_{z}}^{}\frac{\left\lbrack Z_{j} - sh_{\gamma}\left( \tau_{j} \right) \right\rbrack^{2}}{\sigma_{j}^{2}}.\]

The count term is independent of \(s\). The thinning factor \(1/2\)
and the validation-only effort indices match the split observation
scheme.

For \(0 < \alpha < 1\), define the split-likelihood set by

\begin{equation}\label{eq:likelihood}
C_{\alpha} = \left\{ \vartheta:\frac{L_{v}\left( \widehat{\vartheta} \right)}{L_{v}(\vartheta)} \leq \frac{1}{\alpha} \right\} = \left\{ \vartheta:\ell_{v}(\vartheta) \geq b \right\},\quad\quad b = \ell_{v}\left( \widehat{\vartheta} \right) + \log\alpha.
\end{equation}

The estimate in the numerator is fixed conditional on training, but its
likelihood is evaluated on the validation observations. Common
log-likelihood constants cancel in the comparison. The coverage argument
uses the full normalized validation density \(L_{v}\), including those
constants.

Let \(\vartheta^{*}\) be the true parameter under the model. Conditional
on training, \(L_{v}\left( \widehat{\vartheta} \right)\) is a normalized
candidate density for the independent validation data. Integrating its
ratio to the true validation density gives

\[\mathbb{E}_{\vartheta^{*}}\left\lbrack \frac{L_{v}\left( \widehat{\vartheta} \right)}{L_{v}\left( \vartheta^{*} \right)}\, \middle| \,\text{training} \right\rbrack \leq 1.\]

Markov's inequality therefore gives
\(\mathbb{P}_{\vartheta^{*}}\left( \vartheta^{*} \in C_{\alpha} \right) \geq 1 - \alpha\)~\citep{R7}.
This reasoning uses the independence induced by Poisson thinning and the
allocation of distinct effort observations. Conditioning additionally on
the unsplit counts would destroy the count independence used in the
argument.

Let \(X_{0}\) be a fixed positive box containing the true reduced
parameter \(\xi^{*}\), and define

\[C_{D} = C_{\alpha} \cap \left( X_{0} \times (0,\infty) \right),\quad\quad\mathcal{T}_{\eta} = \{ D_{\eta}(\xi,s):(\xi,s) \in C_{D}\}.\]

On the event \(\vartheta^{*} \in C_{\alpha}\), the true target belongs
to \(\mathcal{T}_{\eta}\). Consequently, any sound outer interval
\(\lbrack L,U\rbrack\) containing the entire image \(\mathcal{T}_{\eta}\)
inherits the same coverage bound. Coverage requires the observation
model and inclusion of \(\xi^{*}\) in \(X_{0}\). A data-selected domain
needs its own inclusion guarantee; the numerical enclosure must retain
the full feasible image.

\subsection{Exact feasible scale
section}\label{exact-feasible-scale-section}

Fix \(\xi \in X_{0}\). For positive validation effort times and
variances, with at least one effort observation, write
\(h_{j} = h_{\gamma}\left( \tau_{j} \right)\) and define

\[J(\xi) = \sum_{j \in \mathcal{V}_{z}}^{}\frac{h_{j}^{2}}{\sigma_{j}^{2}} > 0,\quad\quad\widehat{s}(\xi) = \frac{\sum_{j \in \mathcal{V}_{z}}^{}h_{j}Z_{j}/\sigma_{j}^{2}}{J(\xi)},\]

\[\ell_{z}^{*}(\xi) = - \frac{1}{2}\sum_{j \in \mathcal{V}_{z}}^{}\frac{\left\lbrack Z_{j} - \widehat{s}(\xi)h_{j} \right\rbrack^{2}}{\sigma_{j}^{2}},\quad\quad \mathcal{M}(\xi) = \ell_{y}(\xi) + \ell_{z}^{*}(\xi) - b.\]

The quantity \(\widehat{s}\) is the unconstrained weighted least-squares
estimate and may be nonpositive. Completing the square gives the
identity

\begin{equation}\label{eq:profile}
\ell_{v}(\xi,s) - b = \mathcal{M}(\xi) - \frac{J(\xi)}{2}\left\lbrack s - \widehat{s}(\xi) \right\rbrack^{2}.
\end{equation}

Thus \(\ell_{z}^{*}\) is the effort log-likelihood maximum over the real
line; positivity of the physical scale is imposed separately when
forming the feasible section.

\textbf{Lemma 1 (profile reduction).} Let

\[S(\xi) = \{ s > 0:\ell_{v}(\xi,s) \geq b\}.\]

If \(\mathcal{M}(\xi) < 0\), then \(S(\xi)\) is empty. If \(\mathcal{M}(\xi) \geq 0\),
define

\[r_{s}(\xi) = \sqrt{\frac{2\mathcal{M}(\xi)}{J(\xi)}}.\]

Then

\[S(\xi) = \left\lbrack \widehat{s}(\xi) - r_{s}(\xi),\widehat{s}(\xi) + r_{s}(\xi) \right\rbrack \cap (0,\infty).\]

This section is nonempty exactly when \(\widehat{s} + r_{s} > 0\). For a
nonempty section, set

\[s_{U}(\xi) = \widehat{s}(\xi) + r_{s}(\xi),\quad\quad s_{L}(\xi) = \max\{ 0,\widehat{s}(\xi) - r_{s}(\xi)\}.\]

The target infimum on \(S(\xi)\) is \(D_{\eta}\left( \xi,s_{U} \right)\)
and is attained. Its supremum is \(D_{\eta}\left( \xi,s_{L} \right)\) when
\(s_{L} > 0\), and is the unattained limit \(R(\xi)\) when
\(s_{L} = 0\).

\textbf{Proof.} Since \(J > 0\), the completed-square identity is
nonnegative exactly when
\(\left( s - \widehat{s} \right)^{2} \leq 2\mathcal{M}/J\). Negative \(\mathcal{M}\) gives
no solution; otherwise intersecting the resulting closed interval with
\((0,\infty)\) gives the stated section. The strict decrease of
\(D_{\eta}(\xi,s)\) established in Section 3.3 gives the endpoint
statements. When \(s_{L} = 0\), arbitrarily small positive scales belong
to the section, but zero itself is excluded. The supremum is therefore
the limit \(R(\xi)\). \(\square\)

The boundary cases follow directly. If \(\mathcal{M} = 0\) and
\(\widehat{s} > 0\), the section is the singleton \(\{\widehat{s}\}\).
If \(\mathcal{M} \geq 0\) but \(s_{U} \leq 0\), there is no positive feasible
scale. The closed numerical bound \(s_{L}=0\) still excludes zero as a physical parameter.

\subsection{Reduced endpoint problems and numerical
obligations}\label{reduced-endpoint-problems-and-numerical-obligations}

Let \(\Xi_{F} = \{\xi \in X_{0}:S(\xi) \neq \varnothing\}\). For
\(\xi \in \Xi_{F}\), define

\[d_{-}(\xi) = D_{\eta}\left( \xi,s_{U}(\xi) \right),\quad\quad d_{+}(\xi) = \left\{ \begin{matrix}
D_{\eta}\left( \xi,s_{L}(\xi) \right), & s_{L}(\xi) > 0, \\
R(\xi), & s_{L}(\xi) = 0.
\end{matrix} \right.\ \]

For nonempty \(C_{D}\), its target endpoints satisfy

\[\inf\mathcal{T}_{\eta} = \inf_{\xi \in \Xi_{F}}d_{-}(\xi),\quad\quad\sup\mathcal{T}_{\eta} = \sup_{\xi \in \Xi_{F}}d_{+}(\xi).\]

These identities eliminate scale from the search while retaining
uncertainty in \(\xi\). Global attainment is a separate question. The identities allow arbitrary positive effort times and
known positive variances. Experiments retain two-time implementations;
general-schedule support has only scalar technical tests.

\citet{R5} give the general endpoint
reformulation; Lemma 1 exploits the quadratic effort likelihood of this
model. At fixed \(\xi\) the section is exact, but a retained box can
still be infeasible, and its zero scale bound need not imply feasible
scales approaching zero (Section 5.4).

The search must preserve every unresolved feasible parameter. Outer
bounds enclose the target image; verified witnesses bound its endpoints
from within. These guarantees concern fixed data.

\section{Box bounds and the scale-strip
test}\label{scale-contraction-and-computational-enclosures}

This section derives the box bounds used by the search and the
scale-strip test, which is the main methodological step. Sections
5.1--5.3 enclose exposure increments, validation-count likelihoods and
feasible scales on a parameter box. Section 5.4 states the strip test,
proves that it removes no feasible parameter, and identifies when it
tightens the target upper bound (RQ2). Section 6 uses these bounds to
enclose the target endpoints.

\subsection{Definitions and
assumptions}\label{definitions-and-assumptions}

Let \(X \subseteq X_{0}\) be a positive, finite box for
\(\xi = (K,a,d,\rho,\gamma)\), and let \(s > 0\). With the clock
\(h_{\gamma}\) and exposure \(E(z;a,d,\rho) = E_{\xi}(z)\) of Section 3.1,
define the exposure increment

\[\Delta(z,v;a,d,\rho) = E(z + v;a,d,\rho) - E(z;a,d,\rho).\]

Here \(z \geq 0\), \(v > 0\), and \(a,d,\rho > 0\). On the count
partition \(0 = t_{0} < \cdots < t_{q} = T\), the validation means in
Section 4 can be written as

\[\mu_{i}(\xi) = \frac{K}{2}e^{- E\left( z_{i} \right)}\left( 1 - e^{- \Delta\left( z_{i},v_{i} \right)} \right),\]

where \(z_{i} = h_{\gamma}\left( t_{i - 1} \right)\) and
\(v_{i} = h_{\gamma}\left( t_{i} \right) - h_{\gamma}\left( t_{i - 1} \right)\).
The factor \(1/2\) is inherited from the observation split and is
unchanged across methods. For fixed \(\eta > 0\), the target is

\[D_{\eta}(\xi,s) = Ke^{- E\left( h_{\gamma}(T) \right)}\left( 1 - e^{- \Delta\left( h_{\gamma}(T),\eta/s \right)} \right).\]

The evaluated implementation fixes \(T = 10\) and \(\eta = 5\). It uses two
validation effort observations at \(\tau\) and \(2\tau\), with
\(\tau = 5\), and a known positive noise standard deviation \(\sigma\).
Effort observations may be negative. Throughout the enclosure arguments,
superscripts \(-\) and \(+\) denote lower and upper bounds, not
derivatives.

The proofs concern real functions. Numerical validity also requires
enclosing interval operations, outward conversion and supported inputs (Section 6.4).

\subsection{Exposure-increment
enclosure}\label{exposure-increment-enclosure}

Lemma 2 (Appendix I.1) bounds exposure increments by opposing corners of
an independent rectangle, retaining validity under physical parameter
dependencies.

Enclosing \(E\left( z_{i} \right)\) and
\(\Delta\left( z_{i},v_{i} \right)\) gives intervals for the positive
means \(\mu_{i}\). Write \(y_{i} = Y_{i}^{v}\) for the observed
validation counts. For \(y \geq 0\), let \(g_{y}(x) = y\log x - x\),
with \(g_{0}(x) = - x\). On a positive mean interval, \(g_{y}\) is
maximized at \(x = y\) when this point belongs to the interval, and
otherwise at the appropriate endpoint. Thus

\[\ell_{y}(\xi) \leq \sum_{i}^{}\sup_{x \in \left\lbrack \mu_{i}^{-},\mu_{i}^{+} \right\rbrack}g_{y_{i}}(x).\]

Both scale-ablation arms omit the optional composition refinement used
in supporting studies (Appendices B.2 and C). Proposition 1 requires
only a sound count bound.

\subsection{From exact profiling to box scale
bounds}\label{from-exact-profiling-to-box-scale-bounds}

Box evaluation of the profiles in Section 4.2 gives a scale interval
containing every feasible scale in the box. Its endpoints bound the
union of the pointwise sections over the box. A negative upper
likelihood margin excludes the box; otherwise feasibility remains
unresolved. Appendix I.2 gives the version-specific formulas.

Write this interval as \(\left\lbrack s^{-},s^{+} \right\rbrack\), with
a nonnegative lower endpoint and a positive upper endpoint. A zero lower bound records only a numerical enclosure.

\subsection{Scale-strip exclusion and target-bound
transfer}\label{scale-strip-exclusion-and-target-bound-transfer}

Let \(\left\lbrack b^{-},b^{+} \right\rbrack\) enclose the exact
threshold \(b\) defined in Section 4.1.

Let the profile test retain \(X\) with scale enclosure
\(\left\lbrack s^{-},s^{+} \right\rbrack\), where
\(0 \leq s^{-} \leq s^{+}\) and \(s^{+} > 0\). These are box bounds, distinct from the pointwise endpoints of Section 4. Let \(C_{y}^{+}(X)\) bound the count log likelihood on \(X\),
and let \(H_{j}(X)\) enclose \(h_{\gamma}\left( \tau_{j} \right)\). For
\(0 \leq \lambda \leq s^{+}\), evaluate

\begin{equation}\label{eq:strip}
Q(X,\lambda) = C_{y}^{+}(X) - \sum_{j}^{}\frac{\left( Z_{j} - \lbrack 0,\lambda\rbrack H_{j}(X) \right)^{2}}{2\sigma_{j}^{2}} - \left\lbrack b^{-},b^{+} \right\rbrack.
\end{equation}

The sum runs over validation effort observations. Each operation must
enclose its real counterpart. In particular, a residual interval
crossing zero has squared lower bound zero. The extension to \(s = 0\)
only enlarges the tested strip; the physical parameter remains positive.
Using one interval \(\lbrack 0,\lambda\rbrack\) in each residual relaxes their
dependence on the common scale and gives a conservative bound.

\textbf{Proposition 1 (scale-strip exclusion).} If \(Q^{+}(X,\lambda) < 0\),
the strip \(X \times (0,\lambda\rbrack\) contains no likelihood-feasible
point. Set \(\widetilde{s}^{-} = \max\left( s^{-},\lambda \right)\). Then

\[C_{D} \cap \left( X \times (0,\infty) \right) \subseteq X \times \left\lbrack \widetilde{s}^{-},s^{+} \right\rbrack.\]

If the test succeeds at \(\lambda = s^{+}\), \(X\) contains no feasible
reduced parameter and can be discarded. Otherwise, let \(U_{\lambda}\) enclose
\(\sup_{\xi \in X}D_{\eta}\left( \xi,\widetilde{s}^{-} \right)\) from
above, using the limit \(R(\xi)\) when \(\widetilde{s}^{-} = 0\). If
\(U_{old}\) is the preceding valid target upper bound, then
\(\min\left( U_{old},U_{\lambda} \right)\) bounds every target feasible in
\(X\).

\textbf{Proof.} For \(\xi \in X\) and \(0 < s \leq \lambda\), the count
contribution is at most \(C_{y}^{+}(X)\) and the residual intervals
contain the effort terms. Hence
\(\ell_{v}(\xi,s) - b \leq Q^{+}(X,\lambda) < 0\). Every feasible point must
therefore have \(s > \lambda\) and remain inside the preceding profile
enclosure. This proves the inclusion. At \(\lambda = s^{+}\), no positive
feasible scale remains. Otherwise, monotonicity from Section 3.3 gives
\(D_{\eta}(\xi,s) \leq D_{\eta}\left( \xi,\widetilde{s}^{-} \right) \leq U_{\lambda}\),
with the stated limit when \(\widetilde{s}^{-} = 0\). Both \(U_{\lambda}\)
and \(U_{old}\) bound the feasible targets, so their minimum does too.
\(\square\)

The implementation tests \(s^{+}\) first. If it cannot exclude the whole
strip, it performs eight bisection trials on
\(\left\lbrack 0,s^{+} \right\rbrack\). Only a strict negative upper
margin permits a cut; zero is retained. An unsuccessful trial gives no
feasibility conclusion. Each accepted cut is justified separately, so
preservation is independent of monotone floating-point outcomes. The
trials need not find the largest admissible cut. Cutoffs denote exact
binary values, and retaining a rejected cutoff as a closed lower
endpoint is conservative.

A cut can tighten a target bound without pruning a box. The experiments in Section 8 compare the search with this strip test enabled (S-on) and
disabled (S-off).

\subsubsection{When the strip test can improve a profile
enclosure}\label{when-the-strip-test-can-improve-a-profile-enclosure}

Consider one Gaussian effort observation with \(z = 4\), \(\sigma = 1\),
a nuisance factor \(h \in \lbrack 1,2\rbrack\), and a constant count
contribution \(C\) with \(C - b = 1/2\). The exact condition is
\(|4 - sh| \leq 1\). Its projection onto the positive scale axis is
\(\lbrack 3/2,5\rbrack\). Computing the profile through separate
interval bounds gives \(q = 4h \in \lbrack 4,8\rbrack\),
\(J = h^{2} \in \lbrack 1,4\rbrack\),
\(\widehat{s} = q/J \in \lbrack 1,8\rbrack\), and a radius bound of one.
This particular interval evaluation therefore returns
\(\lbrack 0,9\rbrack\), although profiling at each fixed \(h\) is exact.

For \(0 \leq \lambda < 2\), the strip test has the exact upper margin

\[Q^{+}(\lambda) = \frac{1}{2} - \frac{(4 - 2\lambda)^{2}}{2}.\]

It is strictly negative for \(\lambda < 3/2\) and equals zero at \(\lambda = 3/2\).
Starting from \(\lbrack 0,9\rbrack\), the implemented eight-trial rule,
evaluated here in exact arithmetic, accepts a final cutoff
\(189/128 = 1.4765625\). Each accepted cutoff is justified
independently; equality at \(3/2\) would not permit exclusion. For the
illustrative decreasing target \(g(s) = 1 - \exp( - 1/s)\), the previous
upper limit is one, whereas the contracted bound is
\(1 - \exp( - 128/189) < 1\). The nuisance factor is separated from the
target to isolate dependency loss. Generic contractors, including
ACID~\citep{R2,R3}, may also exclude this strip.

The opposite case is also explicit. With \(z = 0\) and the same \(h\),
\(\sigma\) and \(C - b\), positive feasible scales approach zero. Every
low-scale strip contains feasible points, so no sound strip test can
raise the lower scale endpoint to a positive value. More generally,
contraction need not improve an already tighter target bound, and a
strict mathematical improvement may disappear after outward rounding.

\textbf{Corollary 1 (strict improvement relative to the zero-scale
bound).}

For the paper's target, write
\(R(\xi) = K\exp\left\lbrack - E_{\xi}\left( h_{\gamma}(T) \right) \right\rbrack\).
Since \(0 < E_{\xi}'(z) \leq a\), a certified cutoff \(\lambda > 0\), an
upper bound \(\overline{R}\) on \(R\), and \(a \leq \overline{a}\) imply

\[D_{\eta}(\xi,s) \leq \overline{R}\{ 1 - \exp\left( - \overline{a}\eta/\lambda \right)\},\quad\quad s \geq \lambda.\]

Proof. The exposure increment over the added effort is at most the
scale-adjusted effort times the upper bound on its derivative.
Substitution into the target formula gives the displayed inequality. For
finite positive \(\overline{a},\eta,\lambda,\overline{R}\), this is strictly
below the uncontracted zero-scale bound \(\overline{R}\) in exact
arithmetic. Improvement over an already smaller target bound or after outward rounding remains conditional. Corollary 1 explains the mechanism; the
implemented update intersects the previous upper bound with the target
enclosure at the retained scale endpoint.

\section{Endpoint enclosure under a time
budget}\label{endpoint-enclosure-under-a-time-budget}

This section combines the box bounds of Section 5 with target bounds and
verified witnesses to enclose both endpoints of the target range (RQ3).
Section 6.1 bounds the target on a box, Section 6.2 defines the witness
brackets and endpoint gaps, Section 6.3 gives the budgeted algorithm,
and Section 6.4 states the numerical conditions under which the
guarantees hold.

\subsection{Target enclosure with explicit optimization in
\texorpdfstring{\(a\)}{a}}\label{target-enclosure-with-explicit-optimization-in-a}

Set \(H = E\left( h_{\gamma}(T);1,d,\rho \right)\) and
\(V = \Delta\left( h_{\gamma}(T),\eta/s;1,d,\rho \right)\). Then

\[D_{\eta} = Kf(a,H,V),\quad\quad f(a,H,V) = e^{- aH}\left( 1 - e^{- aV} \right).\]

Lemma 3 (Appendix I.3) optimizes the detection-rate coordinate over the
independent exposure--increment rectangle, checking the admissible
stationary point and both endpoints. Dependencies can leave this
enclosure loose.

For fixed \(\xi\), the target decreases with \(s > 0\). Therefore, its
lower bound over the scale enclosure is evaluated at \(s^{+}\) and its
upper bound at \(s^{-}\). When \(s^{-} = 0\), the upper bound uses the
limit \(Ke^{- aH}\) as \(s\) decreases to zero; the generic lower bound
is zero. The target calculation uses Lemma 2 internally to enclose
\(V\). The supporting ablation changes the count-increment and target
calculations separately; they share the same increment-bound principle.

\subsection{Endpoint brackets and numerical
scope}\label{endpoint-brackets-and-numerical-scope}

The scale experiments use interval arithmetic with the same
witness-search policy in both arms. Appendix C identifies the library,
wrapper and finite checks.

Let the feasible set be nonempty, and write \(m_{D} = \inf D_{\eta}\) and
\(M_{D} = \sup D_{\eta}\) over that set. If a verified witness \(w\) has a
target enclosure \(\left\lbrack L_{w},U_{w} \right\rbrack\), then

\begin{equation}\label{eq:brackets}
L_{out} \leq m_{D} \leq \min_{w}U_{w},\quad\quad\max_{w}L_{w} \leq M_{D} \leq U_{out}.
\end{equation}

The endpoint gaps are \(\min_{w}U_{w} - L_{out}\) and
\(U_{out} - \max_{w}L_{w}\). Denote their maximum by \(G\), measured in expected faults. Witness feasibility uses a likelihood lower
bound at least \(b^{+}\). Witness endpoints certify only the corresponding extremum brackets.
Inclusion of the true target remains a sampling event.

\subsection{Budgeted enclosure
algorithm}\label{budgeted-enclosure-algorithm}

Algorithm 1 retains unresolved regions and verifies profile-based
witness candidates by interval evaluation. The separate retrospective
local-optimization study is described in Appendix E.3.

The scale experiments use budget-only mode and record tolerance
attainment without stopping.

Algorithm 1. Target-endpoint enclosure on a fixed dataset.

\begin{enumerate}
\def\labelenumi{\arabic{enumi}.}
\tightlist
\item
  Fix the positive parameter box \(X_{0}\), the data, a threshold
  enclosure \(\left\lbrack b^{-},b^{+} \right\rbrack\), tolerance
  \(\varepsilon > 0\), and node and time budgets. Initialize the active
  collection with \(X_{0}\).
\item
  Evaluate each new box and its feasible-scale enclosure. Apply the
  strip test of Proposition 1 when enabled. Discard the box only after
  sound exclusion of all its feasible scales. Otherwise retain its
  target enclosure, intersecting its upper bound with the bound at the
  contracted lower scale. Search for witnesses and keep only those whose
  likelihood lower bound is at least \(b^{+}\).
\item
  If all boxes have been soundly excluded and no witness exists, the
  feasible set is empty. Any conflict with a verified witness is an
  error. The recorded scale campaign starts with verified witnesses and
  treats an empty frontier as an error.
\item
  Form the current outer interval from the smallest lower and largest
  upper target endpoints of the active boxes. Intersect it with earlier
  outer intervals. Reject an empty intersection or a conflict with a
  verified witness.
\item
  When witnesses exist, compute upper bounds on both endpoint gaps. In
  tolerance-stop mode, return an attained-tolerance result only if both
  are at most \(\varepsilon\). In budget-only mode, record attainment
  and continue. If a budget is exhausted, return the current outer
  interval, available witnesses and unresolved gaps.
\item
  Bisect a box associated with an unresolved endpoint. Apply Step 2 to
  both children before replacing the parent; retained children and
  excluded regions must cover it. If no split is representable, retain
  the frontier and return a partial enclosure. On child-evaluation
  failure, raise an error and issue no new certificate. Otherwise repeat
  from Step 3.
\end{enumerate}

\textbf{Proposition 2 (conditional enclosure invariant).} Suppose the
initial domain contains every reduced parameter under consideration;
every discarded box contains no feasible point; every retained box's
interval contains all targets feasible in that box; accepted witnesses
are feasible with enclosing target intervals; and subdivision covers the
parent. Then, at every completed iteration with a nonempty feasible set,
the running outer interval contains its target image. If \(m_{D}\) and \(M_{D}\)
are the target infimum and supremum, the witness bounds in Section 6.2 hold. A budget stop preserves these statements. With upward-rounded
endpoint gaps, an attained-tolerance result implies that each extremum
lies in a bracket of width at most \(\varepsilon\).

\textbf{Proof.} Initially, the active box covers all feasible reduced
parameters. Removing an infeasible box loses none, and replacing a
parent by covering children preserves coverage. Thus the active
collection continues to cover all feasible parameters. Its minimum lower
and maximum upper target endpoints enclose every feasible target. Each
earlier outer interval has the same property, so their intersection also
encloses the image. For a feasible witness \(w\),
\(m_{D} \leq D_{\eta}(w) \leq U_{w}\) and \(L_{w} \leq D_{\eta}(w) \leq M_{D}\), which
give the endpoint brackets after taking the corresponding minimum and
maximum over witnesses. Stopping without removing unresolved active
boxes leaves these inclusions intact. Finally, upper bounds on the
bracket widths imply the stated tolerance conclusion. \(\square\)

This specializes the standard inclusion
invariant~\citep{R10,R11}. Runtime guards detect some contradictions; proof of every premise rests on the numerical contract.

\begin{figure}[tbp]
\centering
\includegraphics[width=0.90\linewidth,keepaspectratio]{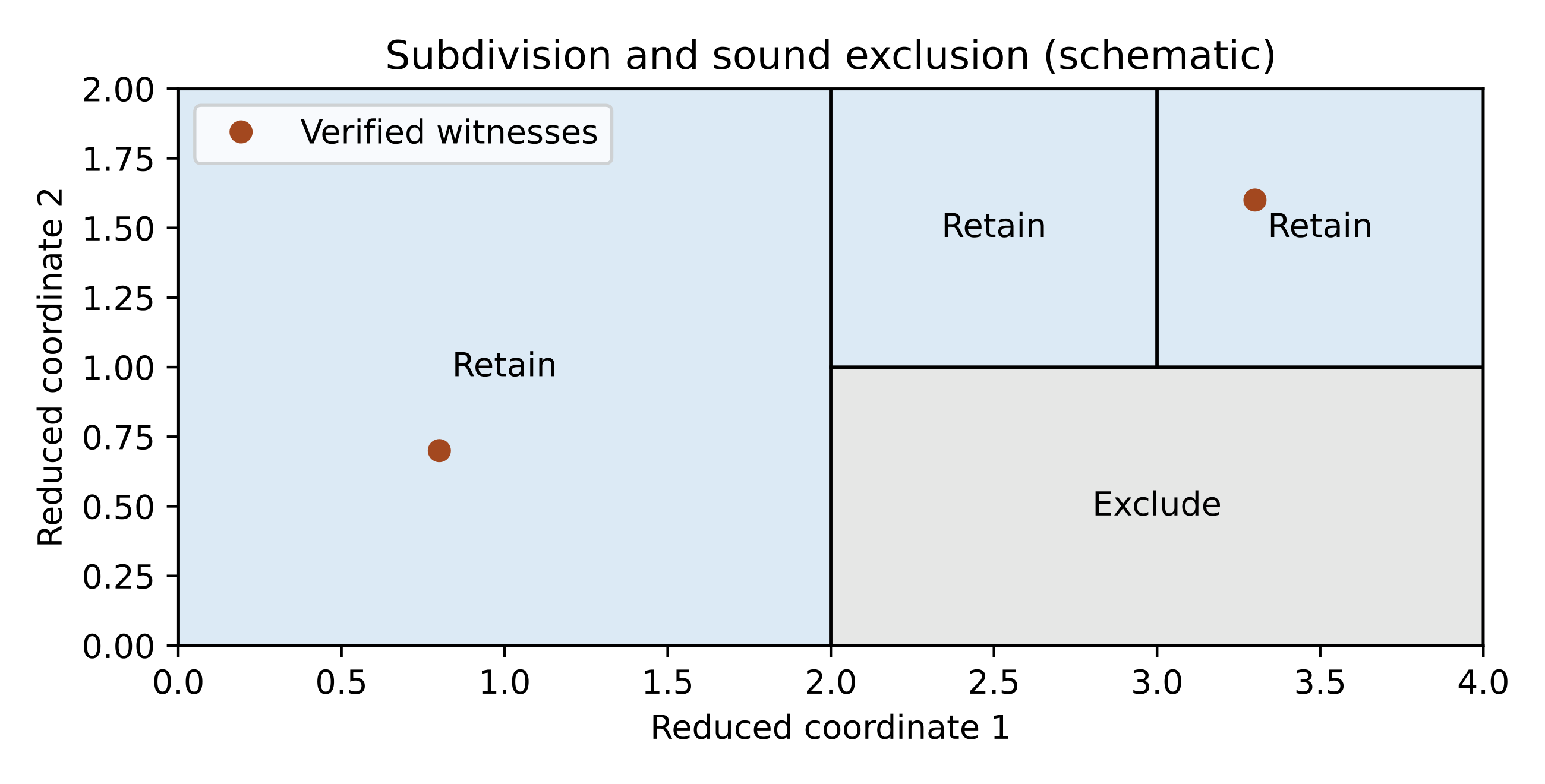}
\caption{Schematic subdivision of two coordinates. Excluded boxes
require sound infeasibility bounds; retained boxes cover unresolved
possibilities. Verified witnesses provide inner endpoint information.}\label{fig:2}
\end{figure}

\subsection{Proof-to-code correspondence and numerical
boundary}\label{proof-to-code-correspondence-and-numerical-boundary}

The endpoint bounds require directed rounding, interval operations that
preserve inclusion and sound conversion between number formats
\citep[Sections~\mbox{4--7}]{R20}. Arb supplies
midpoint-radius arithmetic~\citep{R21}, and the wrapper must preserve
inclusion when it converts inputs and exports bounds. The checks cover
recorded binary64 inputs treated as exact dyadic numbers, 128-bit
evaluation and outward-rounded exports. Nonfinite inputs and pre-conversion decimal values fall outside these checks.

These requirements govern both the bounds and the search. When a residual
interval crosses zero, the lower bound on its square must be zero.
The search may cut a strip only after establishing strict exclusion,
and it updates the target enclosure by intersecting valid bounds.

The parent remains on the frontier until the search completes the child
evaluations. If the budget expires, the search retains the frontier.
A failed evaluation yields no new certificate. Appendices C and J.2
link these requirements to the source code and finite checks. Their scope is the recorded implementation.

\section{Experimental design}\label{paired-evaluation-of-scale-contraction}

The following terms are used in the experiments.

\begin{center}
\small
\begin{tabular}{@{}>{\raggedright\arraybackslash}p{0.22\textwidth}>{\raggedright\arraybackslash}p{0.56\textwidth}>{\raggedright\arraybackslash}p{0.12\textwidth}@{}}
\toprule
Label & Meaning & Defined in \\
\midrule
O2, O3 & Scheduled fault counts; calibrated effort measurements & 3.2 \\
S-on, S-off & Search with and without the scale-strip test (the two arms) & 5.4, 7 \\
Witness & Verified feasible parameter point; it gives an inner bound on an endpoint & 6.2 \\
Endpoint gap & Distance between an outer bound and the nearest witness bound, in expected faults; the maximum gap is the larger of the two & 6.2 \\
Attainment & Both endpoint gaps at most 0.5 expected faults & 7 \\
Fixed-work, equal-time & Runs limited to 800 splits; runs limited to 120 seconds and read at 10, 30 and 120 seconds & 7 \\
Common box & The same 31 boxes per dataset, evaluated by both arms & 7 \\
WCA, Other & Witness-confirmed ambiguity; other unresolved threshold decisions & 8.8 \\
\bottomrule
\end{tabular}
\end{center}

The scale ablation uses 240 datasets: six configurations, two
effort-noise levels and 20 replicates per cell. S-on enables the strip
test and eight trials; S-off disables both. Data, thresholds, precision,
subdivision and witness policies are shared. Both omit composition and
start from common verified witnesses. Appendix J.3 gives the domain and observation design; Appendix C
identifies sources. Table~\ref{tab:config} reports the generating
parameters (also used in the supporting studies).
Each configuration supplies 40 of the 240 datasets (20 each at effort-noise standard deviations 1 and 3). We use generating scale 2, horizon 10, added effort 5 and inferential level 0.05; the broad box is in Appendix J.3.

\begin{table}[tbp]
\caption{Generating configurations and target scale. Remaining
capacity \(B_T=s\exp(-\gamma T)/\gamma\), ratio \(5/B_T\), target
\(D^{*}\) and remaining fault mean \(R^{*}\) use generating values
(\(T=10,s=2\), additional effort 5). The last four columns are
descriptive calculations.}\label{tab:config}
\centering\small
\setlength{\tabcolsep}{2pt}
\begin{tabular}{@{}lrrrrrrrrr@{}}
\toprule
Configuration & \(K\)&\(a\)&\(d\)&\(\rho\)&\(\gamma\)&\(B_T\)&\(5/B_T\)&\(D^{*}\)&\(R^{*}\)\\
\midrule
Central &200&.40&.60&2.0&.120&5.020&0.996&24.174&38.941\\
Low counts &90&.18&.25&6.0&.300&0.332&15.064&11.256&80.257\\
High counts &450&.75&1.20&0.7&.060&18.294&0.273&1.886&2.228\\
Slow clock &200&.40&.60&2.0&.035&40.268&0.124&8.889&14.117\\
Fast clock &200&.40&.60&2.0&.330&0.224&22.368&60.816&106.128\\
Large rho &200&.40&.60&7.5&.120&5.020&0.996&41.863&70.728\\
\bottomrule
\end{tabular}
\end{table}

Under the generating clock, the added effort exceeds the remaining
capacity in Low counts and Fast clock (80/240 datasets, 33.3\%).
In Central and Large rho (another 80/240), it consumes about 99.6\%
of that capacity. Low counts and Fast clock therefore represent a
hypothetical provision of increased effort under a changed schedule,
assuming the same exposure-response function, beyond what continued
waiting on the original clock can supply. The other four configurations
permit that effort under the original clock. The target is unchanged
in every configuration; the classification uses generating values only,
not an estimated capacity or a feasible-set constraint.

Attainment requires both endpoint gaps to be at most 0.5 expected
faults, a numerical tolerance rather than a release criterion.
Fixed-work runs allow 800 splits with a 600-second safety limit;
equal-time runs allow 120 seconds without a split cap. Both continue
after attainment.

Dataset-level paired bootstrap analysis uses 10,000 stratified samples
with equal weights for the 12 cells~\citep{R22}. Secondary
intervals lack simultaneous coverage. Appendix J.3 records the design
and analysis specification.

Common-box evaluation uses a solver-independent tree: 31 boxes per
dataset to depth four, including descendants of rejected boxes.
Tie-breaking splits only the first four coordinates, limiting the box
family tested.

\section{Experimental results}\label{experimental-results}
\subsection{Common-box comparison}\label{design-and-common-box-evidence}

\begin{longtable}[]{@{}
  >{\raggedright\arraybackslash}p{(\columnwidth - 2\tabcolsep) * \real{0.5000}}
  >{\raggedright\arraybackslash}p{(\columnwidth - 2\tabcolsep) * \real{0.5000}}@{}}
\caption{Independent common-box comparison across 240 datasets. Pruned
boxes are reported separately and are not assigned zero width.}\label{tab:original-1}\\
\toprule\noalign{}
\begin{minipage}[b]{\linewidth}\raggedright
Quantity
\end{minipage} & \begin{minipage}[b]{\linewidth}\raggedright
Count
\end{minipage} \\
\midrule\noalign{}
\endfirsthead
\toprule\noalign{}
\begin{minipage}[b]{\linewidth}\raggedright
Quantity
\end{minipage} & \begin{minipage}[b]{\linewidth}\raggedright
Count
\end{minipage} \\
\midrule\noalign{}
\endhead
\bottomrule\noalign{}
\endlastfoot
Paired boxes evaluated & 7,440 \\
Boxes retained by both arms & 6,756 \\
Boxes rejected by S-off & 684 \\
Boxes rejected by S-on & 684 \\
Strictly smaller upper bound under S-on, among joint survivors &
5,152 \\
Equal upper bounds, among joint survivors & 1,604 \\
Larger upper bound under S-on, among joint survivors & 0 \\
\end{longtable}

Mean within-dataset upper-bound reduction is 34.062 {[}32.409,
35.733{]}, conditional on joint retention. Datasets are the statistical
units. Equal pruning counts show tighter retained boxes without
additional exclusion.

\subsection{Fixed-work comparison}\label{fixed-work-comparison}

Both arms completed 800 splits and 1,601 profile evaluations per dataset
before the safety limit. Contraction can change box selection. Positive
paired reduction in maximum endpoint gap favors S-on.

\begin{longtable}[]{@{}
  >{\raggedright\arraybackslash}p{(\columnwidth - 8\tabcolsep) * \real{0.0846}}
  >{\raggedright\arraybackslash}p{(\columnwidth - 8\tabcolsep) * \real{0.1538}}
  >{\raggedright\arraybackslash}p{(\columnwidth - 8\tabcolsep) * \real{0.1538}}
  >{\raggedright\arraybackslash}p{(\columnwidth - 8\tabcolsep) * \real{0.3923}}
  >{\raggedright\arraybackslash}p{(\columnwidth - 8\tabcolsep) * \real{0.2154}}@{}}
\caption{Fixed-work endpoint gaps. Medians summarize arms separately;
mean reductions and bootstrap intervals use paired dataset differences.
Better/equal/worse uses exact exported-value equality.}\label{tab:original-2}\\
\toprule\noalign{}
\begin{minipage}[b]{\linewidth}\raggedright
Splits
\end{minipage} & \begin{minipage}[b]{\linewidth}\raggedright
Median gap S-off
\end{minipage} & \begin{minipage}[b]{\linewidth}\raggedright
Median gap S-on
\end{minipage} & \begin{minipage}[b]{\linewidth}\raggedright
Mean paired reduction {[}95\% interval{]}
\end{minipage} & \begin{minipage}[b]{\linewidth}\raggedright
Better/\allowbreak equal/\allowbreak worse
\end{minipage} \\
\midrule\noalign{}
\endfirsthead
\toprule\noalign{}
\begin{minipage}[b]{\linewidth}\raggedright
Splits
\end{minipage} & \begin{minipage}[b]{\linewidth}\raggedright
Median gap S-off
\end{minipage} & \begin{minipage}[b]{\linewidth}\raggedright
Median gap S-on
\end{minipage} & \begin{minipage}[b]{\linewidth}\raggedright
Mean paired reduction {[}95\% interval{]}
\end{minipage} & \begin{minipage}[b]{\linewidth}\raggedright
Better/\allowbreak equal/\allowbreak worse
\end{minipage} \\
\midrule\noalign{}
\endhead
\bottomrule\noalign{}
\endlastfoot
200 & 176.895 & 114.293 & 53.966 {[}50.517, 57.634{]} & 235/5/0 \\
400 & 145.714 & 93.418 & 47.208 {[}44.412, 50.041{]} & 236/4/0 \\
800 & 119.143 & 75.711 & 40.566 {[}37.920, 43.295{]} & 236/4/0 \\
\end{longtable}

Both arms attain tolerance on 2/240 datasets. Most cases remain
unresolved; the equal-time contrast remains primary.

Fixed-work timings reflect up to four concurrent processes. Equal-time
runs were sequential on one machine.

\subsection{Equal-time comparison and
cost}\label{equal-time-comparison-and-cost}

The equal-time campaign comprises 240 primary pairs and 48 repeat pairs.
Outcomes at 10, 30 and 120 seconds use the last completed state within
each horizon. The clock includes runner preparation and search. Appendix
J.4 specifies exclusions, stops and timing repeats.

Runs were sequential on an Azure Standard D4s\_v4 (Xeon Platinum 8272CL,
four logical CPUs, 16 GB RAM), with one OpenBLAS/OpenMP thread. Prespecified
hashes determined arm order (Appendix C).

All 288 pairs have complete horizon outcomes and no execution errors.
Four of 576 arms stop at the floating-point subdivision floor, already
within tolerance; all others reach the time budget. The prespecified
primary contrast is

\[{\widehat{\Delta}}_{120} = \frac{1}{240}\sum_{i = 1}^{240}\left( I_{i,on}(120) - I_{i,off}(120) \right),\]

The indicator requires valid endpoint brackets with maximum gap at most
0.5. Failures remain in the denominator; the primary sample excludes repeats.

Both arms attain tolerance on the same five datasets (2.08\%): zero
percentage-point difference. The bootstrap interval {[}0, 0{]} reflects
no discordant pairs. RQ4 has a negative result on its primary outcome: the strip test did not increase attainment. The interval is not evidence of equivalence. At 10 and 30 seconds, both attain
on the same two and four datasets.

\begin{longtable}[]{@{}
  >{\raggedright\arraybackslash}p{(\columnwidth - 8\tabcolsep) * \real{0.1077}}
  >{\raggedright\arraybackslash}p{(\columnwidth - 8\tabcolsep) * \real{0.1462}}
  >{\raggedright\arraybackslash}p{(\columnwidth - 8\tabcolsep) * \real{0.1462}}
  >{\raggedright\arraybackslash}p{(\columnwidth - 8\tabcolsep) * \real{0.3846}}
  >{\raggedright\arraybackslash}p{(\columnwidth - 8\tabcolsep) * \real{0.2154}}@{}}
\caption{Equal-time gaps on 240 primary pairs. Positive reduction favors
S-on. Secondary bootstrap intervals lack multiplicity correction;
equality uses exported values.}\label{tab:original-3}\\
\toprule\noalign{}
\begin{minipage}[b]{\linewidth}\raggedright
Time (s)
\end{minipage} & \begin{minipage}[b]{\linewidth}\raggedright
Median gap S-off
\end{minipage} & \begin{minipage}[b]{\linewidth}\raggedright
Median gap S-on
\end{minipage} & \begin{minipage}[b]{\linewidth}\raggedright
Mean paired reduction {[}95\% interval{]}
\end{minipage} & \begin{minipage}[b]{\linewidth}\raggedright
Better/\allowbreak equal/\allowbreak worse
\end{minipage} \\
\midrule\noalign{}
\endfirsthead
\toprule\noalign{}
\begin{minipage}[b]{\linewidth}\raggedright
Time (s)
\end{minipage} & \begin{minipage}[b]{\linewidth}\raggedright
Median gap S-off
\end{minipage} & \begin{minipage}[b]{\linewidth}\raggedright
Median gap S-on
\end{minipage} & \begin{minipage}[b]{\linewidth}\raggedright
Mean paired reduction {[}95\% interval{]}
\end{minipage} & \begin{minipage}[b]{\linewidth}\raggedright
Better/\allowbreak equal/\allowbreak worse
\end{minipage} \\
\midrule\noalign{}
\endhead
\bottomrule\noalign{}
\endlastfoot
10 & 113.865 & 78.073 & 31.365 {[}28.637, 34.122{]} & 201/0/39 \\
30 & 81.035 & 55.291 & 25.161 {[}23.024, 27.359{]} & 195/0/45 \\
120 & 50.103 & 33.810 & 17.271 {[}15.582, 19.001{]} & 186/2/52 \\
\end{longtable}

At 120 seconds, S-on improves gaps on 77.5\% of datasets and worsens
them on 21.7\%. Mean upper-bound reduction is 16.509 {[}14.897,
18.158{]}. Witness changes also affect gaps; outer-bound tightening does
not explain the full reduction.

\begin{longtable}[]{@{}
  >{\raggedright\arraybackslash}p{(\columnwidth - 4\tabcolsep) * \real{0.2923}}
  >{\raggedright\arraybackslash}p{(\columnwidth - 4\tabcolsep) * \real{0.2308}}
  >{\raggedright\arraybackslash}p{(\columnwidth - 4\tabcolsep) * \real{0.4769}}@{}}
\caption{Paired computational differences at 120 seconds (240 datasets),
S-on minus S-off. Negative values mean that S-on did less of the work in
that row. Profiling includes the full profile evaluation, not only the
strip test.}\label{tab:original-4}\\
\toprule\noalign{}
\begin{minipage}[b]{\linewidth}\raggedright
Quantity
\end{minipage} & \begin{minipage}[b]{\linewidth}\raggedright
Contrast
\end{minipage} & \begin{minipage}[b]{\linewidth}\raggedright
Mean difference {[}95\% bootstrap interval{]}
\end{minipage} \\
\midrule\noalign{}
\endfirsthead
\toprule\noalign{}
\begin{minipage}[b]{\linewidth}\raggedright
Quantity
\end{minipage} & \begin{minipage}[b]{\linewidth}\raggedright
Contrast
\end{minipage} & \begin{minipage}[b]{\linewidth}\raggedright
Mean difference {[}95\% bootstrap interval{]}
\end{minipage} \\
\midrule\noalign{}
\endhead
\bottomrule\noalign{}
\endlastfoot
Completed subdivisions & S-on minus S-off & $-$2,558.42 {[}$-$2,659.94,
$-$2,463.31{]} \\
Active boxes & S-on minus S-off & $-$2,181.16 {[}$-$2,263.52, $-$2,101.69{]} \\
Profiling time (s) & S-on minus S-off & 19.62 {[}19.40, 19.83{]} \\
Witness-search time (s) & S-on minus S-off & $-$19.41 {[}$-$19.68, $-$19.11{]} \\
\end{longtable}

S-on spends more time profiling and completes fewer subdivisions; the
gap differences combine this direct cost with changes in the visited
boxes and witnesses. The 19.62-second difference measures complete profile evaluation, not the cost of the eight trials alone. The benefit varies by design cell (Figure 3, right).
It is largest for the slow-clock configuration at the higher noise
level and negative on average in both high-count cells. These exploratory cell contrasts leave open when to enable the strip test (Appendix J.4).

\begin{figure}[tbp]
\centering
\includegraphics[width=0.90\linewidth,keepaspectratio]{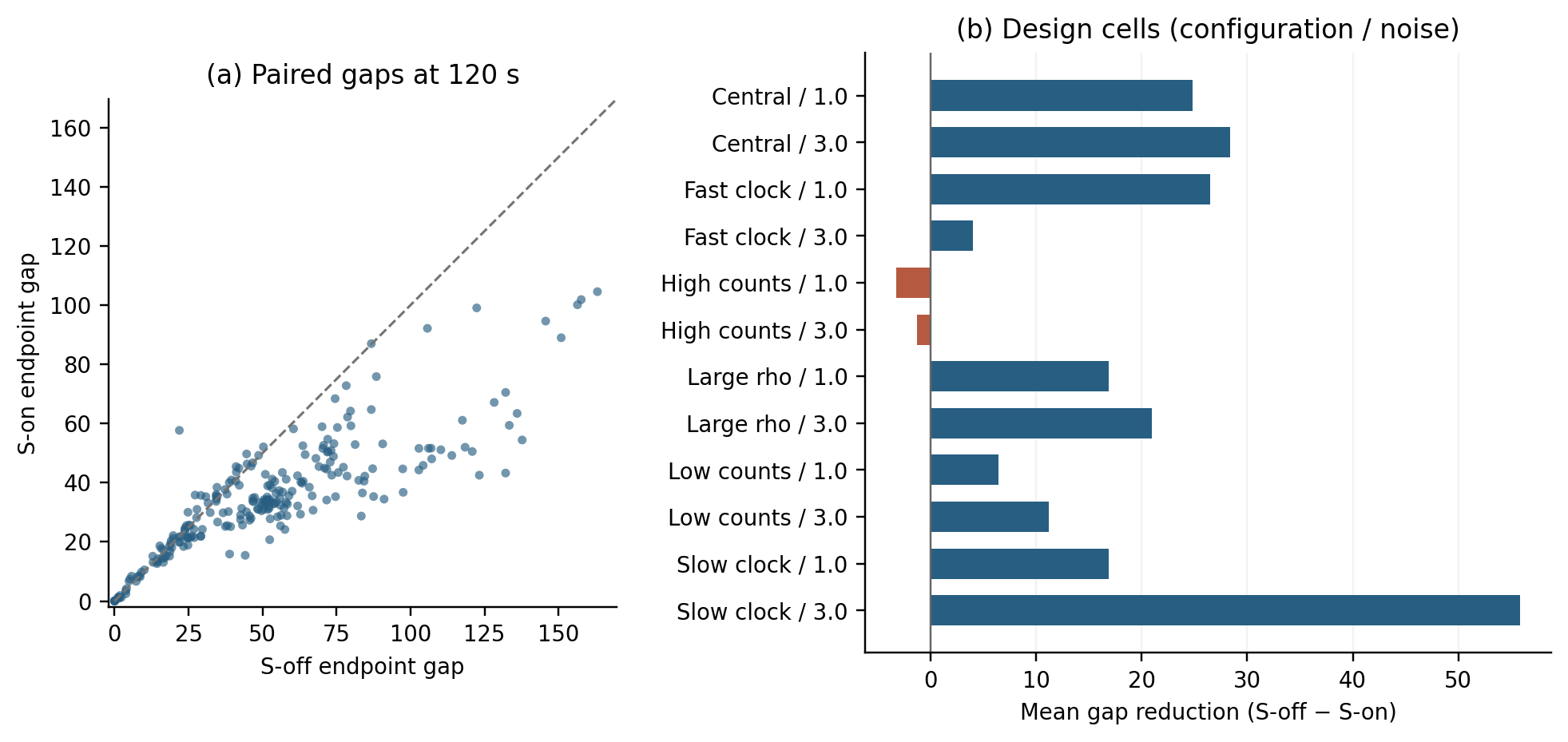}
\caption{Maximum endpoint gaps at 120 seconds, in expected faults. Left:
240 paired gaps; points below the equality line favor S-on. Right:
descriptive mean reductions by cell; bars are point estimates, not
confidence intervals.}\label{fig:3}
\end{figure}

All 24 repeated datasets retain the sign of their gap difference across
three runs. Near-equal runtimes reflect the shared budget, not speedup.

\subsection{Relative endpoint gaps}\label{relative-gaps}

The generating targets vary from 1.886 to 60.816 expected faults
(median 17.715). As a retrospective descriptive analysis, we normalize
each stored 120-second maximum endpoint gap \(G_i\) by its positive
generating target \(D_i^{*}\) and remaining mean \(R_i^{*}\).
These ratios measure numerical endpoint-bracket uncertainty relative
to the target scale, not prediction error. We take medians of individual
ratios, retaining the 240 primary pairs and excluding timing repeats.
Table~\ref{tab:relative} pools the noise levels within each configuration.
Appendix H.2 identifies the records and calculation.

\begin{table}[tbp]
\caption{Retrospective relative maximum endpoint gaps at 120 seconds.
Each configuration has 40 datasets; the overall row uses all 240.}\label{tab:relative}
\centering\small
\begin{tabular}{@{}lrrrr@{}}
\toprule
 & \multicolumn{2}{c}{Median \(G_i/D_i^{*}\)} & \multicolumn{2}{c}{Median \(G_i/R_i^{*}\)}\\
\cmidrule(lr){2-3}\cmidrule(lr){4-5}
Configuration & S-off & S-on & S-off & S-on\\
\midrule
Central & 2.518 & 1.567 & 1.563 & 0.973 \\
Low counts & 2.207 & 1.894 & 0.309 & 0.266 \\
High counts & 14.602 & 17.703 & 12.363 & 14.988 \\
Slow clock & 8.433 & 4.693 & 5.311 & 2.955 \\
Fast clock & 0.836 & 0.408 & 0.479 & 0.234 \\
Large rho & 1.253 & 0.838 & 0.742 & 0.496 \\
All & 2.595 & 1.676 & 1.284 & 0.805 \\
\bottomrule
\end{tabular}
\end{table}

The overall median ratio to the true target decreases from 2.595 to
1.676; to the remaining mean it decreases from 1.284 to 0.805.
The mean paired reduction in \(G_i/D_i^{*}\) is 0.911.
The high-count configuration has the smallest generating target:
its median relative gap increases from 14.602 to 17.703.
The ratios expose substantial unresolved numerical uncertainty even
where the absolute gap decreases. They use simulation truth and cannot
serve as a deployment metric or replace the prespecified absolute
tolerance. No new runs or hypothesis tests were used.

\subsection{Supporting studies of the enclosure
components}\label{evidence-for-supporting-enclosure-components}

Two supporting studies assess the enclosure components used by the
algorithm. The first compares four methods over 1,200 datasets and three
search domains. The full method attains tolerance in 85.58\%, 33.08\%
and 3.25\% of the tight, medium and broad cases. The comparison supports
improvement over its historical comparator, but not the planned
five-percentage-point gain (Appendix D.1).

The second study removes the count-increment bound, the target bound, or
both on 120 datasets. Each removal reduces tolerance attainment, while
the full calculation costs more per box. Even the full method attains
tolerance in only 5/120 broad-domain cases, with median maximum gap 56.924 in that full-method/broad-domain stratum (Appendices D.2 and H.2).

These studies use different arithmetic, budgets and comparators from the
scale experiment, and are reported separately; scale contraction is outside these comparisons (Appendix C).

\subsection{Retrospective witness augmentation}\label{witness-augmentation}

A separate diagnostic in Appendix E.3 applies SLSQP with four starts
per endpoint and interval verification to the same 240 datasets.
SLSQP reported success in 1,919 of 1,920 runs; 1,882 candidates passed the interval feasibility check. Accepted candidates
improved both inner bounds of the common initialization on all 240
datasets. Combined with the stored 800-split results, the witnesses
reduced the mean maximum gap by 17.595 expected faults (S-off) and
13.421 (S-on); attainment changed from 2 to 2 and from 2 to 4,
respectively. The original outer bounds and search paths remain
unchanged. Its separately incurred cost precludes an equal-time
comparison with the 40.566 mean paired reduction from contraction
at 800 splits.

\subsection{Decision rule and diagnostic coverage}\label{what-the-bounds-establish}

\textit{Decision rule.}
For a prespecified threshold \(\delta\) in expected fault-count units,
we ask whether \(D_\eta \geq \delta\). A nonempty outer interval
\([L,U]\) gives three possible answers. The answer is \emph{yes} if
\(L \geq \delta\) and \emph{no} if \(U < \delta\). When
\(L < \delta \leq U\), the decision remains \emph{undecided}.
Empty sets and computational errors have separate statuses and supply
no endpoints for this rule.

On the coverage event, the interval contains the true target, so either
directional answer must be correct. Under the stated model and domain
assumptions, the probability of each type of directional error is
therefore at most \(\alpha\).

\textit{Coverage and width.}
In the separate simulation study in Appendix E.2, the intervals covered
the generating target in 1,199 of 1,200 tight-domain cases and all
1,200 cases in each of the medium and broad domains. Yet at the
diagnostic threshold \(0.5R\), all 1,200 broad-domain cases were undecided.

Here \(R\) is the expected number of remaining faults under the generating
parameters. Median interval width divided by \(R\) rose from 0.445 in the
tight domain to 1.350 in the medium domain and 5.539 in the broad domain.
The ratio can exceed one because \(R\) fixes the generating count
coordinates while the confidence set allows them to vary.
Both the diagnostic threshold and the centring of the two narrower
domains use information unavailable to a test manager.

\textit{A decision before endpoint convergence.}
Consider a threshold of 50 expected faults. For one low-count dataset
at 120 seconds, the outward-rounded interval was \([0.031,51.858]\)
in the S-off arm and \([0.031,49.670]\) in the S-on arm.
The first interval straddles 50, leaving the question open.
The second lies entirely below 50, giving a \emph{no} decision even
though neither arm met the endpoint-gap tolerance.

We selected this example retrospectively to illustrate the rule.
It provides no prespecified estimate of decision performance.
Appendix J.1 identifies the record. Rectangular bounds can remain
loose because they relax dependencies. The share attributable to this relaxation remains unquantified (Appendix E.1).

\subsection{Witness-confirmed ambiguity in threshold decisions}\label{sources-of-undecided-outcomes}

The remaining gaps raise a practical question: how often do they block a
threshold decision? We reanalysed the stored 120-second snapshots of the
240 primary pairs without rerunning the solver (Appendix J.5). The snapshots and decision counts are included in the reproducibility archive~\citep{R24}. The
analysis was specified after the primary results were known; the
thresholds \(\delta \in \{10, 25, 50, 100\}\) expected faults were fixed
before any decision was counted.

Verified witnesses can establish ambiguity within the fixed likelihood
set. Let \(\lbrack I^{-}, I^{+}\rbrack\) denote the endpoint witness
bounds: \(I^{-}\) is the smallest witness upper bound and \(I^{+}\) the
largest witness lower bound. If \(I^{-}<\delta\leq I^{+}\), two feasible
points have targets below and at or above \(\delta\). We label this
outcome \emph{witness-confirmed ambiguity}. Further computation over the
same set cannot make all its targets satisfy one side of the decision
rule. Remaining undecided cases are labelled \emph{other unresolved}:
their cause remains uncertain. These cases may
reflect incomplete computation, ambiguity not yet witnessed, or both.

\begin{table}[tbp]
\caption{Threshold decisions at 120 seconds over 240 datasets
(retrospective). All 117 directional decisions across both arms and four thresholds were ``no'' and agreed with the generating target. No ``yes'' decisions were observed. WCA: witness-confirmed
ambiguity; Other: other unresolved cases.}\label{tab:original-5}
\centering
\begin{tabular}{@{}lcccccc@{}}
\toprule
 & \multicolumn{3}{c}{S-off} & \multicolumn{3}{c}{S-on} \\
\cmidrule(lr){2-4}\cmidrule(lr){5-7}
\(\delta\) & No & WCA & Other & No & WCA & Other \\
\midrule
10 & 1 & 159 & 80 & 0 & 162 & 78 \\
25 & 3 & 218 & 19 & 2 & 220 & 18 \\
50 & 7 & 211 & 22 & 9 & 210 & 21 \\
100 & 47 & 170 & 23 & 48 & 170 & 22 \\
\bottomrule
\end{tabular}
\end{table}

Among undecided S-on cases at 120 seconds (Table~\ref{tab:original-5}),
witnesses confirmed ambiguity in 162/240 (67.5\%), 220/238 (92.4\%),
210/231 (90.9\%) and 170/192 (88.5\%) at thresholds of 10, 25, 50
and 100 expected faults, respectively. For example, at 50, further
search over the same set cannot settle 210 of the 231 outstanding
decisions. For the other 21, the available evidence leaves open
whether a longer search could settle the decision.
The median width of the witness range is 128.35 expected faults for
S-off and 131.77 for S-on, and its median ratio to the generating target
is about 7.6. The median outer widths are 206.02 and 180.45. In this broad domain, with two validation
effort observations, the likelihood set itself is wide. The other-unresolved group is largest at \(\delta=10\), but its cause
cannot be identified from the available witnesses. The lower outer
endpoint stays below one expected fault in 225 of 240 datasets in both
arms; the strip test directly tightens only the upper bound. For
witness-confirmed cases, resolving the decision would require changing
the likelihood-compatible set, for example through additional justified
information. The effect of more or more precise effort observations on
decision performance was not evaluated.
The contraction step changes
these counts by at most three datasets per threshold.

\section{Discussion and limitations}\label{reliability-interpretation-and-limitations}

The outer interval can be wide for two reasons. The likelihood set may
admit a wide range of target values, and the search may still leave
either endpoint poorly localized. Witness brackets bound the remaining
computational error. Narrowing these brackets improves endpoint accuracy
without reducing uncertainty in the data or establishing model adequacy.

\subsection{Limitations of the computational evidence}\label{computational-evidence}

The scale ablation covers one broad domain, with 20 datasets per cell
and five attained cases per arm. Secondary intervals lack multiplicity
correction. Hardware portability remains untested (one machine and 24 repeated datasets). Since runs continue after attainment, time to convergence is unavailable.

Broad-domain and relative-gap results show that numerical improvement can still leave decisions unresolved.

\subsection{Limitations of statistical and application
scope}\label{statistical-and-application-scope}

Tight and medium domains were centered on generating parameters; they do
not establish data-driven domain inclusion. Oracle-threshold diagnostics
are exploratory (Appendix E.2). The historical supplementary
implementation uses a 1:2 effort schedule and excludes fixed
coordinates; the general interval implementation is unevaluated.

Brooks\_p1 supplies monthly valid-error counts and CPU
exposure~\citep{R23}. Counts match O2; evidence for calibrated independent Gaussian effort data required by O3 is missing. No solver
or coverage evaluation was performed (Appendix G).

\subsection{Limitations of the novelty claim and external
comparison}\label{novelty-and-external-comparison}

S-on/S-off measures one operation within one solver.
A controlled comparison with a six-dimensional interval branch-and-bound baseline and generic contractors such as HC4 or ACID remains outstanding; Appendix F describes the limited IbexOpt pilot. The strip test uses
eight trials; an analytic cutoff could reduce overhead but requires
verified arithmetic and a separate comparison. Integrated SLSQP witness
generation likewise needs a new equal-time evaluation. The retrospective
diagnostic and optimizer records (Appendices E.3 and F) remain separate
from the scale ablation.

The split-likelihood threshold provides finite-sample coverage under
the stated assumptions. A conventional full-data likelihood-ratio
interval could provide a width and decision comparison, subject to its
calibration assumptions. The experiments use a recorded count split and
effort-time allocation per dataset; split sensitivity remains
unevaluated. Both comparisons require additional experiments.
Operational use requires calibrated effort measurements, observation-model
validation and a feasible effort-provision plan.

\section{Conclusion}\label{conclusion}

RQ1: Ideal fault counts identify the reduced coordinates in the
positive model, but leave the fixed-effort target varying over
\((0,R(\xi))\). Calibrated effort observations constrain the scale.
For RQ2, a strict negative upper bound on the joint likelihood margin
over a low-scale strip excludes that strip without loss of feasible
parameters. A positive certified cutoff gives a strictly smaller
zero-scale upper bound in exact arithmetic; improvement over an
already tighter bound or after rounding is not guaranteed. RQ3:
profiling, sound box bounds and verified witnesses enclose both
endpoints at completed budget stops under the numerical contract.

RQ4 has a negative primary result. At 120 seconds both arms met the
tolerance on the same five of 240 datasets (2.08\%). The mean paired
maximum-gap reduction was 17.271 expected faults (95\% bootstrap
interval 15.582 to 19.001), but S-on had a larger gap on 52 datasets
and spent more time profiling. The median relative gap remained
1.676 times the generating target with contraction.
In the retrospective threshold analysis, all directional decisions
were negative; at 50 expected faults, 210 of the 231 undecided S-on
cases had witness-confirmed ambiguity. These findings delimit the
computational and inferential benefit under the tested design.

\backmatter

\section*{Supplementary information}

This author preprint revises the presentation of the manuscript submitted
to IJSAEM on 22 December 2026. The official experimental outcomes and
solver are unchanged. The additional relative-gap and effort-capacity
summaries use archived records; their descriptive status is stated in
Sections 7 and 8.4.

Online Resource 1 contains Appendices A--J cited in the text: methodological
comparison, auxiliary proofs, numerical scope, supporting experiments,
diagnostics, the Brooks\_p1 assessment, the archive map, the enclosure
proofs and additional inference and execution details. Online Resource 2
explains how to retrieve the decision files from the archive~\citep{R24},
verify its integrity and reproduce the counts in Table~\ref{tab:original-5} and Table J1.

\section*{Statements and Declarations}

\begin{itemize}
\item Funding: The authors received no funding for this research.
\item Author contributions: Quyet-Thang Huynh conceived the study, developed the methodology, conducted the mathematical analysis and wrote the original manuscript. Ngoc-Toan Nguyen developed the software. Both authors verified the results, analysed the experimental data, revised the manuscript and approved the final version.
\item Ethics approval and consent: The study used simulated data and aggregate software testing records. It involved no human participants or animals and included no identifiable personal data.

\item Consent for publication: Not applicable.
\item Use of artificial intelligence: The authors used ChatGPT and Codex (OpenAI) to edit the text, refine the presentation of the methods and results, and prepare the LaTeX files. They also used these tools to write verification scripts, compare reported values with archived experimental records, and check the correspondence between the mathematical conditions and the archived implementation. These checks used existing results and involved no new solver runs. The authors used Claude (Anthropic) to help write the scripts for the retrospective analysis of threshold decisions. The authors take responsibility for the content of the manuscript.
\item Competing interests: Both authors declare that they have no competing interests.
\item Data availability: The reproducibility archive~\citep{R24} contains the simulated inputs, experimental results, equal-time snapshots, threshold grid and retrospective results reported in Section 8.8. Appendix H of Online Resource 1 maps the evidence to the archived files, including the retrospective normalizations in Section 8.4.
\item Code availability: The same archive~\citep{R24} provides the solver, experimental analysis code, original decision-analysis files and portable replay script. Online Resource 2 gives replay instructions. Numerical guarantees retain their version-specific scope and arithmetic assumptions. Replay verifies stored outputs; arithmetic validity and execution times remain outside its scope.
\end{itemize}


\begin{thebibliography}{99}
\bibitem[Aggarwal et al.(2024)]{R14} Aggarwal A, Kumar S and Gupta R (2024). Testing coverage based NHPP
software reliability growth modeling with testing effort and
change-point. \textit{International Journal of System Assurance Engineering and
Management} 15: 5157--5166. \url{https://doi.org/10.1007/s13198-024-02504-7}.

\bibitem[Borgqvist et al.(2026)]{R18} Borgqvist JG, Browning AP, Ohlsson F, et al (2026). Framing structural
identifiability in terms of parameter symmetries. arXiv:2410.03757v3,
revised 27 March 2026. \url{https://arxiv.org/abs/2410.03757v3}.

\bibitem[Borisov and Metelkin(2020)]{R6} Borisov I and Metelkin E (2020). Confidence intervals by constrained
optimization: An algorithm and software package for practical
identifiability analysis in systems biology. \textit{PLOS Computational Biology} 16: e1008495. \url{https://doi.org/10.1371/journal.pcbi.1008495}.

\bibitem[Brooks and Motley(1980)]{R23} Brooks WD and Motley RW (1980). Analysis of Discrete Software Reliability
Models, Technical Report RADC-TR-80-84, Rome Air Development Center,
April 1980. Archive identifier AD-A086334.
\url{https://archive.org/details/DTIC_ADA086334}.

\bibitem[Chabert and Jaulin(2009)]{R4} Chabert G and Jaulin L (2009). Contractor programming. \textit{Artificial
Intelligence} 173: 1079--1100. \url{https://doi.org/10.1016/j.artint.2009.03.002}.

\bibitem[Gupta and Jain(2026)]{R16} Gupta R and Jain M (2026). Optimizing reliability and release time of
testing effort dependent module-based SRGM with multi-fault severity
integration. \textit{Annals of Operations Research} 2026. \url{https://doi.org/10.1007/s10479-026-07123-y}.

\bibitem[Huynh(2026a)]{R9} Huynh QT (2026a). Reproducibility Package for ``An Executable Audit of
Software Reliability Growth Models: Validity, Fitted Shape, and Limits
of Inference''. Version 1.2.1. Zenodo, 2026. \url{https://doi.org/10.5281/zenodo.23589336}.

\bibitem[Huynh(2026b)]{S8} Huynh QT (2026b). An Executable Audit of Software Reliability Growth Models:
Validity, Fitted Shape, and Limits of Inference. arXiv:2611.39425, 2026.
\url{https://arxiv.org/abs/2611.39425}. Preprint.

\bibitem[Huynh and Nguyen(2026)]{R24} Huynh QT and Nguyen NT (2026). Reproducibility data and code for likelihood-based enclosures and threshold decisions in NHPP software reliability growth. Version 1.1. Zenodo. \url{https://doi.org/10.5281/zenodo.25510037}.

\bibitem[IBEX developers(n.d.a)]{R1} IBEX developers (n.d.a). Contractors, including the section on shaving. IBEX
2.9 documentation. \url{https://ibex-team.github.io/ibex-lib/contractor.html}
(accessed 14 December 2026).

\bibitem[Jaulin et al.(2001)]{R10} Jaulin L, Kieffer M, Didrit O, et al (2001). \textit{Applied Interval Analysis:
With Examples in Parameter and State Estimation, Robust Control and
Robotics}. Springer. \url{https://doi.org/10.1007/978-1-4471-0249-6}.

\bibitem[Jaulin and Walter(1993)]{R11} Jaulin L and Walter É (1993). Set inversion via interval analysis for
nonlinear bounded-error estimation. \textit{Automatica} 29(4): 1053--1064.
\url{https://doi.org/10.1016/0005-1098(93)90106-4}.

\bibitem[Johansson(2017)]{R21} Johansson F (2017). Arb: Efficient Arbitrary-Precision Midpoint-Radius
Interval Arithmetic. \textit{IEEE Transactions on Computers} 66:
1281--1292. \url{https://doi.org/10.1109/TC.2017.2690633}.

\bibitem[Kaido et al.(2019)]{R8} Kaido H, Molinari F and Stoye J (2019). Confidence intervals for projections
of partially identified parameters. \textit{Econometrica} 87: 1397--1432.
\url{https://doi.org/10.3982/ECTA14075}.

\bibitem[Kuo et al.(2001)]{R12} Kuo S-Y, Huang C-Y and Lyu MR (2001). Framework for modeling software
reliability, using various testing-efforts and fault-detection rates.
\textit{IEEE Transactions on Reliability} 50: 310--320. \url{https://doi.org/10.1109/24.974129}.

\bibitem[Morris et al.(2019)]{R22} Morris TP, White IR and Crowther MJ (2019). Using simulation studies to
evaluate statistical methods. \textit{Statistics in Medicine} 38:
2074--2102. \url{https://doi.org/10.1002/sim.8086}.

\bibitem[Nagaraju et al.(2020)]{R13} Nagaraju V, Jayasinghe C and Fiondella L (2020). Optimal test activity
allocation for covariate software reliability and security models.
\textit{Journal of Systems and Software} 168: 110643. \url{https://doi.org/10.1016/j.jss.2020.110643}.

\bibitem[Neveu and Trombettoni(2013)]{R2} Neveu B and Trombettoni G (2013). Adaptive Constructive Interval
Disjunction. In: \textit{2013 IEEE 25th International Conference on Tools with
Artificial Intelligence}, pp. 900--906. \url{https://doi.org/10.1109/ICTAI.2013.138}.

\bibitem[Neveu et al.(2015)]{R3} Neveu B, Trombettoni G and Araya I (2015). Adaptive constructive interval
disjunction: algorithms and experiments. \textit{Constraints} 20: 452--467.
\url{https://doi.org/10.1007/s10601-015-9180-3}.

\bibitem[Qiao et al.(2025)]{R15} Qiao Y, Han Q, Han S, et al (2025). Software Reliability Growth Model
Combining Testing Effort Function and Burr-Type Fault Detection Rate.
\textit{Mathematics} 13: 3633. \url{https://doi.org/10.3390/math13223633}.

\bibitem[Reich and Judd(2020)]{R5} Reich G and Judd K (2020). Efficient Likelihood Ratio Confidence Intervals
using Constrained Optimization. Working paper, 29 January 2020.
\url{https://kenjudd.org/wp-content/uploads/2024/09/Efficient-Likelihood-Ratio-Confidence-Interval.pdf}
(accessed 19 December 2026).

\bibitem[Rump(2010)]{R20} Rump SM (2010). Verification methods: Rigorous results using floating-point
arithmetic. \textit{Acta Numerica} 19: 287--449. \url{https://doi.org/10.1017/S096249291000005X}.

\bibitem[Villaverde and Massonis(2021)]{R19} Villaverde AF and Massonis G (2021). On testing structural identifiability
by a simple scaling method: Relying on scaling symmetries can be
misleading. \textit{PLOS Computational Biology} 17: e1009032. \url{https://doi.org/10.1371/journal.pcbi.1009032}.

\bibitem[Wang et al.(2019)]{R17} Wang W, Xu Y and Hou L (2019). Optimal allocation of test times for
reliability growth testing with interval-valued model parameters.
\textit{Proceedings of the Institution of Mechanical Engineers, Part O: Journal of Risk and Reliability} 233: 791--802. \url{https://doi.org/10.1177/1748006X19827425}.

\bibitem[Wasserman et al.(2020)]{R7} Wasserman L, Ramdas A and Balakrishnan S (2020). Universal inference.
\textit{Proceedings of the National Academy of Sciences} 117: 16880--16890.
\url{https://doi.org/10.1073/pnas.1922664117}.
\end{thebibliography}
\end{document}


\sloppy
\maketitle
This supplement provides methodological comparisons, supporting proofs,
component experiments and numerical scope. Each study retains its own
implementation and budget. Author--year citations are used throughout; the cited sources are listed
at the end of this document. Paths such as \texttt{v017/search.py} name directories and
files in the reproducibility archive; the directory names identify the
implementation version.

\section*{Appendix A. Methodological
comparison}\label{appendix-a.-methodological-comparison}

The exclusion operation belongs to interval shaving and contractor
methods~\citep{R1,R2,R3,R4}. ACID combines slice contraction with
adaptive filtering effort~\citep{R3} (Sections 3--4). Our
construction uses a fixed bisection allowance on one scale coordinate.
It bounds the joint count--effort likelihood over a complete low-scale
strip, then transfers the retained endpoint to the target through
monotonicity. Its proposed value lies in these model-specific bounds; no
stronger generic consistency or improvement over ACID's adaptive policy
is claimed.

\citet[Sections 3.2 and 4.3]{R4} provide
contractor operations and describe shaving by refuting boundary slices.
Proposition 1 specializes this exclusion principle to the joint count
and effort likelihood. Here, contractor denotes feasible-set-preserving
contraction under the stated enclosure assumptions. Continuity and the other general contractor properties for the finite-precision wrapper remain unproved. Target monotonicity in
scale is distinct from monotonicity of a contractor with respect to box
inclusion. Their paver termination results are not invoked to claim
convergence of the budgeted solver.

Likelihood-constrained endpoint optimization is also established. \citet[Section 2, Proposition 1 and
Remark 1]{R5}
express profile-likelihood endpoints, including continuous nonlinear
transformations, as constrained extrema. Their calibration uses
likelihood-ratio thresholds. Here the threshold comes from split
likelihood~\citep{R7}; the numerical task is to enclose the
resulting extrema under explicit arithmetic and interruption conditions.
The endpoint reformulation is inherited; the calibration differs.

Borisov and Metelkin's CICO method~\citep{R6} computes parameter
endpoints directly, specifies scan bounds and stopping criteria, and
uses NLopt's augmented-Lagrangian framework. The stated convergence
result concerns KKT points~\citep{R6} (``Software
implementation: LikelihoodProfiler''). Our output contract requires
outer bounds for unresolved feasible regions at a budget stop. A solver tolerance or KKT condition alone is insufficient for that enclosure. General profiling is established, and relative efficiency against CICO remains untested.

Reliable global optimization already combines outer bounds and feasible
incumbents~\citep{S1,S2,S3}. In particular, \citet[Algorithm 1]{S3} verify floating-point candidates
by interval evaluation before accepting them. The external witness
diagnostic in Appendix E.3 follows this established separation between
candidate generation and verified acceptance. Their inner-polytope and InHC4 constructions are outside the diagnostic.

\citet[Sections 2.3--3]{S4} couple local
feasible-point search with node selection in interval branch and bound.
Their upper bound is an incumbent bound for a minimization problem; it
must be distinguished from the outer upper endpoint of the target image
considered here. Their strategies feed new feasible solutions back into
the search order. Our retrospective SLSQP augmentation leaves the recorded search trees unchanged; feedback and its computational efficiency remain unevaluated. Scale contraction,
incumbent generation and node selection play distinct roles in this
comparison.

\par\medskip\noindent\begin{minipage}{\linewidth}
Table A1. Methodological comparison and scope of the present
contribution.

\begin{tabular}{@{}
  >{\raggedright\arraybackslash}p{(\columnwidth - 4\tabcolsep) * \real{0.3333}}
  >{\raggedright\arraybackslash}p{(\columnwidth - 4\tabcolsep) * \real{0.3333}}
  >{\raggedright\arraybackslash}p{(\columnwidth - 4\tabcolsep) * \real{0.3333}}@{}}
\toprule\noalign{}
\begin{minipage}[b]{\linewidth}\raggedright
Related method
\end{minipage} & \begin{minipage}[b]{\linewidth}\raggedright
Established content
\end{minipage} & \begin{minipage}[b]{\linewidth}\raggedright
Specific content and boundary here
\end{minipage} \\
\midrule\noalign{}

Contractor programming~\citep{R4} & Composition, intersection
and slice refutation & A likelihood strip test preserving feasible
points; no claim of a new contractor algebra or inherited paver
convergence theorem \\
ACID~\citep{R2,R3} & Slice contraction, hull reconstruction and
adaptive filtering effort & A model-specific likelihood bound on a
complete low-scale strip; fixed filtering allowance, with no claim of
stronger generic consistency \\
Inner-region optimization~\citep{S2,S3} & Feasible incumbent
search, interval verification and monotonicity use & Scale exclusion
transferred to the target outer bound; the SLSQP diagnostic supplies
verified witnesses, not an external outer certificate \\
Likelihood-constrained endpoints~\citep{R5} & Constrained
extrema for parameters and continuous nonlinear transformations &
Split-likelihood threshold and model-specific scale reduction; endpoint
reformulation is inherited \\
CICO~\citep{R6} & Direct parameter endpoints, scan bounds and
numerical stopping criteria & Outer endpoint brackets at budget stops
under the arithmetic contract; no CICO efficiency comparison \\
Incumbent-guided node selection~\citep{S4} & New feasible
solutions guide subsequent node processing & Scale contraction changes
box bounds; the separate SLSQP diagnostic supplies witnesses
retrospectively, with the original node-selection strategy \\
Verified arithmetic~\citep{R21,R20} & Error enclosures, directed
rounding and inclusion obligations & An audited implementation contract
for the recorded inputs; no new arithmetic method or formal verification
of the backend \\
\bottomrule
\end{tabular}
\end{minipage}\par\medskip

\section*{Appendix B. Auxiliary analytical
results}\label{appendix-b.-auxiliary-analytical-results}

\subsection*{B.1 A measurement-precision
benchmark}\label{b.1-a-measurement-precision-benchmark}

To distinguish effort information from computational enclosure quality,
consider the oracle setting in which \(\xi\) is known. Then
\(\widehat{s}\) is normal with mean \(s\) and variance \(J^{- 1}\).
Suppose a known scale range contains the true scale and is bounded below
by \(s_{0} > 0\). Intersect the usual normal confidence interval with
that range. When the intersection is nonempty, its image under the
decreasing target has width at most

\[W_{D} \leq \frac{2z_{1 - \alpha/2}\, \eta aR(\xi)}{s_{0}^{2}\sqrt{J}},\]

where \(z_{1 - \alpha/2}\) is the standard normal quantile. Indeed,
\(F_{\xi}'(x) \leq aR(\xi)\) for \(x \geq z_{T}\), so
\(\left| \partial_{s}D_{\eta} \right| \leq \eta aR(\xi)/s_{0}^{2}\) on the
stipulated scale range. Its intersection with the normal interval has
length at most \(2z_{1 - \alpha/2}/\sqrt{J}\), and the mean-value
theorem gives the bound.

This oracle benchmark relates effort measurement precision to target precision. The full solver has unknown \(\xi\), so the residual numerical gap requires a separate enclosure over parameter boxes.

\subsection*{B.2 Optional composition
bound}\label{b.2-optional-composition-bound}

The notation and count partition are defined in Sections 3--6 of the main manuscript. The scale ablation omits this refinement.
Its occurrence in the supporting studies is specified below and in
Appendix C.

Additive factorial terms, identical in the likelihood comparison, are
omitted. An additional upper bound uses \(M = \sum_{i}^{}\mu_{i}\),
\(n = \sum_{i}^{}y_{i}\), and \(p_{i} = \mu_{i}/M\). Telescoping over
the observation partition gives

\[M = \frac{K}{2}\left( 1 - e^{- E\left( h_{\gamma}(T) \right)} \right),\]

\[\ell_{y} = n\log M - M + \sum_{i}^{}y_{i}\log p_{i}.\]

If \(p_{i} \in \left\lbrack l_{i},u_{i} \right\rbrack\), then for any
\(\nu > 0\),

\[\sum_{i}^{}y_{i}\log p_{i} \leq \nu + \sum_{i}^{}\sup_{q \in \left\lbrack l_{i},u_{i} \right\rbrack}\left( y_{i}\log q - \nu q \right).\]

Indeed, \(\sum_{i}^{}p_{i} = 1\), so adding
\(\nu\left( 1 - \sum_{i}^{}p_{i} \right)\) leaves the left side
unchanged; maximizing each term separately yields the inequality. For
\(y_{i} > 0\), the scalar maximizer is the projection of \(y_{i}/\nu\)
onto the interval; for \(y_{i} = 0\), it is \(l_{i}\). Zero-probability
endpoints use the corresponding limiting convention. Approximate
selection of a positive \(\nu\) affects tightness, while validity
follows from the inequality and sound evaluation of its right side.
Taking the smaller of the two count upper bounds preserves validity.
The count-increment component (INC, archived as D) changes the increment enclosures supplied to the count
bound. The archived implementations use this refinement selectively. In
E-COMP, it is active in Improved and both ablations, but absent from
Baseline. All four D/T variants retain it. The Arb backend used by the
independent S-on/S-off study instead sums the per-bin Poisson upper
bounds; neither arm installs the composition refinement. Thus the
scale-ablation results measure scale contraction with that common count
bound. The exclusion argument requires a sound count upper bound, not
this optional refinement. These source-to-release findings are distinct from numerical acceptance of a historical implementation.

\section*{Appendix C. Numerical versions and recorded
checks}\label{appendix-c.-numerical-versions-and-recorded-checks}

\subsection*{C.1 Historical supplementary
arithmetic}\label{c.1-historical-supplementary-arithmetic}

The supplementary D/T experiment has a separate recorded numerical
implementation:

The supplementary implementation evaluates \(\sigma^{2}\) inside
interval arithmetic in the likelihood, effort profile, threshold and
witness pathways. It uses \texttt{mpmath.iv} 1.3.0 at 25 decimal digits.
Input floats are interpreted as their exact binary values. The
observation times used here have exactly representable differences. The
numerical guarantees remain conditional on the interval backend and the
specified input domain; neither the runtime checks nor the
high-precision reference calculations constitute a formal verification
of that backend. The mpmath documentation describes interval support as
experimental~\citep{S5}. Arbitrary observation schedules,
extreme finite inputs and integer overflow are outside the numerical
checks reported here. The exact mathematical statements are broader than
the evaluated implementation contract.

\subsection*{C.2 Scope of source and implementation
checks}\label{c.2-scope-of-source-and-implementation-checks}

The audit links these obligations to the recorded source and records
finite tests for strict rejection, feasible witness preservation,
child-evaluation failure, outward gap exports and stopping. Additional
checks cover 3,000 rational arithmetic cases, 24 zero-budget runs and an
unsplittable adjacent-float interval. All completed checks passed. The
code is unchanged from the locked release. These are implementation
checks, not a proof of the arithmetic library or an independent review.
Inputs are the recorded binary64 values interpreted as exact dyadic
numbers; intermediate transcendental evaluations use Arb at 128-bit
precision with outward exports. General decimal schedules and
unrestricted nonfinite inputs remain outside the audited numerical
scope.

The numerical guarantee is conditional on the stated enclosure contract,
supported input domain and preservation of unresolved regions. The
original proof--code audit combines source review and finite tests,
including strict exclusion, full-strip rejection, conservative gap
arithmetic, feasible-witness checks and failed child evaluation. These
checks are not a formal verification. Subsequent independent review
reports concern identified adapter revisions and their build chains;
they are insufficient to certify the experimental
implementations or a later binary. Each numerical acceptance must be
tied to the corresponding source, binary, dependencies and input
conversion. Arbitrary decimal schedules
and extreme overflow or NaN paths remain outside the original audit
scope.

\subsection*{C.3 Equal-time execution and record
audit}\label{c.3-equal-time-execution-and-record-audit}

The campaign ran sequentially on one Azure Standard D4s\_v4
virtual machine with an Intel Xeon Platinum 8272CL processor, four
logical CPUs and 16 GB RAM, under Windows Server 2025. Python 3.12.10,
NumPy 2.3.5, SciPy 1.17.0, mpmath 1.3.0 and python-flint 0.9.0 were
recorded. OpenBLAS and OpenMP were restricted to one thread and the
power plan was High performance. The Python patch version differs from
the original Linux execution lock, which recorded 3.12.16; technical
checks passed on the timing machine before timing. The operator recorded no
interruption or concurrent compute workload. These records describe the
execution conditions; variation in the virtualized host remains possible. Arm order is determined by the prespecified SHA256 rule within each
pair.

An integration audit matched the archived execution and analysis sources
to the archived release and verified all 240 archived dataset hashes. It
checked record identities, arm order, chronological histories, endpoint
consistency and the selected horizon snapshots, then reproduced the
paired summaries and bootstrap intervals. Exact-rational subtraction
verified that the exported horizon gaps conservatively bound the
corresponding binary endpoint differences. This audit checks recorded
consistency and analysis, not every likelihood enclosure or the
soundness of the interval backend. The audit and machine records
accompany the execution supplement.

\subsection*{C.4 Composition-bound
reconciliation}\label{c.4-composition-bound-reconciliation}

A later source audit matches the E-COMP backend hashes recorded in all
14,400 compact runs to the archived source. Composition is present in
Improved and the two historical ablations, and absent from Baseline. The
D/T input archive, source manifest and execution record identify the
repaired supplementary code; all four D/T variants retain composition.
The execution lock of the scale campaign and the sources returned from
the timing machine identify the common Arb backend used by S-on and
S-off, which sums per-bin Poisson bounds without installing composition.
The timing machine did not hold a second copy of that backend input; its
identity is traced through the release and the common execution lock. An
optional multinomial development module is not installed in the recorded
scale ablation.

This reconciliation resolves method attribution. It neither
retrospectively validates every numerical operation nor changes the
recorded results. The archived audit package supplies source excerpts, SHA256 manifests,
lock checks and the read-only audit script.

\subsection*{C.5 Numerical obligations and source
locators}\label{c.5-numerical-obligations-and-source-locators}

Table C1 concerns the scale campaign and its archived source copies. E-COMP and D/T retain their separate numerical scope in
C.1--C.4. The supporting files listed below are bundled under
Trace\_Evidence; their exact archive members and SHA256 values are
recorded in Trace\_Manifest.json. Historical checks are reported, not
rerun for this revision.

\begingroup\small
\begin{longtable}[]{@{}
  >{\raggedright\arraybackslash}p{(\columnwidth - 4\tabcolsep) * \real{0.3333}}
  >{\raggedright\arraybackslash}p{(\columnwidth - 4\tabcolsep) * \real{0.3333}}
  >{\raggedright\arraybackslash}p{(\columnwidth - 4\tabcolsep) * \real{0.3333}}@{}}
\caption*{Table C1. Numerical obligations, recorded source and limits of recorded
checks.}\\
\toprule\noalign{}
\begin{minipage}[b]{\linewidth}\raggedright
Obligation
\end{minipage} & \begin{minipage}[b]{\linewidth}\raggedright
Source locator
\end{minipage} & \begin{minipage}[b]{\linewidth}\raggedright
Recorded evidence and limit
\end{minipage} \\
\midrule\noalign{}
\endhead
\bottomrule\noalign{}
\endlastfoot
Threshold and recorded inputs & v017/search.py: prepare;
model\_factory.py: make\_model; endpoint\_interval.py:
Interval.\_\_init\_\_ & EXECUTION\_LOCK.json; v019/source\_trace.json
and edge\_checks.json. Binary64 inputs are exact dyadics; no guarantee
for pre-conversion decimal intent. \\
Residual through zero; strict strip rejection &
v017/endpoint\_interval.py: \_\_pow\_\_; scale\_profile.py:
install/profile/excluded & v017/technical\_checks.json;
v019/edge\_checks.json. Finite checks support selected cases; the strict
upper-margin test remains the proof obligation. \\
Target enclosure and outward export & v017/arb\_backend\_\allowbreak v06\_frozen.py:
target\_bound, lo, hi; scale\_profile.py: profile & Frozen source and
technical checks. Corollary 1 is not a new installed code path.
Arithmetic validity remains conditional on the backend and wrapper. \\
Verified feasible witnesses & v017/arb\_backend\_\allowbreak v06\_frozen.py:
witness, ll\_point; search.py: prepare/add & v019/edge\_checks.json and
source\_trace.json. Optimizer success alone is insufficient to establish
feasibility; the likelihood comparison must pass. \\
Frontier replacement, errors and stopping & v017/search.py: solve,
children, profile, add & v019/edge\_checks.json; recorded source. Parent
retention protects unfinished child evaluation; exceptions issue no new
result. Budget checks occur at completed iterations. \\
Endpoint gaps and timed snapshots & v017/continuous\_metrics.py:
state\_gap, score\_at; v018/integration\_audit.json & Recorded-endpoint
subtraction and horizon consistency checks. Their scope excludes untested
likelihood evaluations or the numerical library. \\
\end{longtable}
\endgroup

\section*{Appendix D. Supporting component
experiments}\label{appendix-d.-supporting-component-experiments}

\subsection*{D.1 E-COMP}\label{d.1-e-comp}

The empirical evidence has three roles. E-COMP tests the supporting
enclosure method against its historical comparator. The supplementary
D/T study separates the exposure and target components. The independent
S-on/S-off study in Section 8 tests scale contraction. Each study
retains its own implementation, protocol and results. The method named
Baseline below is the historical E-COMP comparator; it differs from the
scale-contracted development baseline in Sections 5 and 6.

\subsubsection*{D.1.1 Design and methods}\label{d.1.1-design-and-methods}

E-COMP evaluates computation of target endpoints on simulated
count--effort datasets. It contains six parameter configurations crossed
with two effort-noise levels, \(\sigma = 1\) and \(\sigma = 3\). Each of
the 12 cells contains 100 independently generated datasets. The scale is
\(s = 2\), and \(T = 10\), \(\eta = 5\). Count bins have boundaries
\(0,1.25,\ldots,10\). The inferential level is \(\alpha = 0.05\). The
training-only numerator is obtained by bounded numerical optimization
with a recorded fallback to a valid parameter when needed; the split
argument permits any valid training-only estimate.

\par\medskip\noindent\begin{minipage}{\linewidth}
Table D1. Generating configurations. Each row is crossed with both noise
levels.

\begin{tabular}{@{}
  >{\raggedright\arraybackslash}p{(\columnwidth - 10\tabcolsep) * \real{0.1923}}
  >{\raggedright\arraybackslash}p{(\columnwidth - 10\tabcolsep) * \real{0.1615}}
  >{\raggedright\arraybackslash}p{(\columnwidth - 10\tabcolsep) * \real{0.1615}}
  >{\raggedright\arraybackslash}p{(\columnwidth - 10\tabcolsep) * \real{0.1615}}
  >{\raggedright\arraybackslash}p{(\columnwidth - 10\tabcolsep) * \real{0.1615}}
  >{\raggedright\arraybackslash}p{(\columnwidth - 10\tabcolsep) * \real{0.1615}}@{}}
\toprule\noalign{}
\begin{minipage}[b]{\linewidth}\raggedright
Configuration
\end{minipage} & \begin{minipage}[b]{\linewidth}\raggedright
\(K\)
\end{minipage} & \begin{minipage}[b]{\linewidth}\raggedright
\(a\)
\end{minipage} & \begin{minipage}[b]{\linewidth}\raggedright
\(d\)
\end{minipage} & \begin{minipage}[b]{\linewidth}\raggedright
\(\rho\)
\end{minipage} & \begin{minipage}[b]{\linewidth}\raggedright
\(\gamma\)
\end{minipage} \\
\midrule\noalign{}

Central & 200 & 0.40 & 0.60 & 2.0 & 0.120 \\
Low counts & 90 & 0.18 & 0.25 & 6.0 & 0.300 \\
High counts & 450 & 0.75 & 1.20 & 0.7 & 0.060 \\
Slow clock & 200 & 0.40 & 0.60 & 2.0 & 0.035 \\
Fast clock & 200 & 0.40 & 0.60 & 2.0 & 0.330 \\
Large rho & 200 & 0.40 & 0.60 & 7.5 & 0.120 \\
\bottomrule
\end{tabular}
\end{minipage}\par\medskip

Each dataset is evaluated in three domains: tight and medium boxes with
coordinate-wise deviations of 2\% and 20\% from the generating reduced
coordinates, and a common broad box

\[X_{broad} = \lbrack 80,500\rbrack \times \lbrack 0.15,0.9\rbrack \times \lbrack 0.2,1.4\rbrack \times \lbrack 0.5,8\rbrack \times \lbrack 0.03,0.35\rbrack.\]

The first two domains use simulation truth and measure computational
sensitivity to domain width. Obtaining a trustworthy domain from observations remains a separate task.

Four methods share the data, training numerator, threshold, subdivision
rule, witness policy and budgets. Baseline uses the basic profile and
target enclosures. Improved combines stronger count bounds, intersected
effort-profile bounds and the specialized target enclosure. The grouped
ablation removes the count-increment and specialized target components
but retains the other monotonicity calculations. The scale-intersection
ablation removes only the intersection for the profiled scale estimate;
the precision-term intersection remains active. The design gives 14,400
solver runs. Neither ablation tests the later scale-strip operation.
Source hashes recorded in all 14,400 runs match the archived historical
backend. Improved and both ablations retain the composition bound,
whereas Baseline omits it. Composition is therefore confounded in this grouped comparison.

The common budget is 3,000 splits with a 120-second soft safety limit.
The primary endpoint is attainment of both endpoint gaps at or below
0.5, with the recorded tolerance stopping reason. Time is checked
between iterations and after the tolerance check, so the rule is not a
hard 120-second deadline. A budget stop, error or empty set is not an
endpoint-attainment success. Method order is rotated deterministically
across datasets.

\subsubsection*{D.1.2 Estimand and prespecified
uncertainty}\label{d.1.2-estimand-and-prespecified-uncertainty}

The experimental unit is a dataset. Its three domains and four methods
remain paired. For comparator \(j\), define

\[X_{cr}^{(j)} = \frac{1}{3}\sum_{d = 1}^{3}\left( Y_{crd}^{improved} - Y_{crd}^{j} \right),\quad\quad{\widehat{\Delta}}_{j} = \frac{1}{1200}\sum_{c = 1}^{12}{\sum_{r = 1}^{100}X_{cr}^{(j)}}.\]

Here \(Y\) indicates endpoint attainment. Equal weighting of cells and
domains is fixed by the design. Since each independent dataset
contribution lies in \(\lbrack - 1,1\rbrack\), the planned two-sided
Hoeffding halfwidth is

\[\epsilon_{\alpha} = \sqrt{\frac{2\log(2/\alpha)}{1200}}.\]

The single primary contrast uses \(\alpha = 0.05\). The two secondary
ablation contrasts use \(\alpha = 0.025\) each, giving a separate
Bonferroni-controlled family. The primary and secondary families are not
jointly assigned a single 5\% familywise error guarantee. A stratified
bootstrap with 10,000 resamples and seed 2026102604 is descriptive; it
cannot replace the planned interval when interpreting significance.

\subsubsection*{D.1.3 Attainment and ablation
results}\label{d.1.3-attainment-and-ablation-results}

All 14,400 planned records are present. No computational errors or
certified-empty results were recorded. All runs have endpoint gaps. The
one official timeout belongs to the scale-intersection ablation in the
broad domain and remains in its denominator as a non-attaining result.
This timeout is separate from the two supplementary timeouts reported in
Appendix D.2.

\par\medskip\noindent\begin{minipage}{\linewidth}
Table D2. Official endpoint attainment. Each domain has 1,200 cases per
method; totals have 3,600.

\begin{tabular}{@{}
  >{\raggedright\arraybackslash}p{(\columnwidth - 10\tabcolsep) * \real{0.1923}}
  >{\raggedright\arraybackslash}p{(\columnwidth - 10\tabcolsep) * \real{0.1615}}
  >{\raggedright\arraybackslash}p{(\columnwidth - 10\tabcolsep) * \real{0.1615}}
  >{\raggedright\arraybackslash}p{(\columnwidth - 10\tabcolsep) * \real{0.1615}}
  >{\raggedright\arraybackslash}p{(\columnwidth - 10\tabcolsep) * \real{0.1615}}
  >{\raggedright\arraybackslash}p{(\columnwidth - 10\tabcolsep) * \real{0.1615}}@{}}
\toprule\noalign{}
\begin{minipage}[b]{\linewidth}\raggedright
Method
\end{minipage} & \begin{minipage}[b]{\linewidth}\raggedright
Tight
\end{minipage} & \begin{minipage}[b]{\linewidth}\raggedright
Medium
\end{minipage} & \begin{minipage}[b]{\linewidth}\raggedright
Broad
\end{minipage} & \begin{minipage}[b]{\linewidth}\raggedright
Total
\end{minipage} & \begin{minipage}[b]{\linewidth}\raggedright
Rate (\%)
\end{minipage} \\
\midrule\noalign{}

Baseline & 870 & 224 & 3 & 1,097 & 30.47 \\
Improved & 1,027 & 397 & 39 & 1,463 & 40.64 \\
Grouped bound ablation & 916 & 241 & 13 & 1,170 & 32.50 \\
Scale-intersection ablation & 1,027 & 397 & 39 & 1,463 & 40.64 \\
\bottomrule
\end{tabular}
\end{minipage}\par\medskip

\par\medskip\noindent\begin{minipage}{\linewidth}
Table D3. Prespecified paired contrasts, in percentage points. The
secondary intervals use the separate two-comparison family described
above.

\begin{tabular}{@{}
  >{\raggedright\arraybackslash}p{(\columnwidth - 6\tabcolsep) * \real{0.3385}}
  >{\raggedright\arraybackslash}p{(\columnwidth - 6\tabcolsep) * \real{0.1077}}
  >{\raggedright\arraybackslash}p{(\columnwidth - 6\tabcolsep) * \real{0.2154}}
  >{\raggedright\arraybackslash}p{(\columnwidth - 6\tabcolsep) * \real{0.3385}}@{}}
\toprule\noalign{}
\begin{minipage}[b]{\linewidth}\raggedright
Improved minus comparator
\end{minipage} & \begin{minipage}[b]{\linewidth}\raggedright
Estimate
\end{minipage} & \begin{minipage}[b]{\linewidth}\raggedright
Hoeffding interval
\end{minipage} & \begin{minipage}[b]{\linewidth}\raggedright
Interpretation
\end{minipage} \\
\midrule\noalign{}

Baseline & 10.17 & {[}2.33, 18.01{]} & Positive primary effect \\
Grouped bound ablation & 8.14 & {[}\ensuremath{-}0.41, 16.68{]} & Inconclusive
secondary effect \\
Scale-intersection ablation & 0.00 & {[}\ensuremath{-}8.55, 8.55{]} & No observed
attainment difference \\
\bottomrule
\end{tabular}
\end{minipage}\par\medskip

The primary interval supports higher attainment within the fixed design.
Its lower endpoint falls below the prespecified practical margin of five
percentage points, so an improvement of that size is not established.
The descriptive bootstrap interval, {[}9.36, 10.97{]} percentage points,
cannot replace the planned interval. The grouped ablation remains
inconclusive because its planned interval includes zero. Equal
attainment in the scale-intersection comparison does not establish that
the operation is redundant on other inputs.

Improved attains the tolerance in 85.58\% of tight-domain cases, 33.08\%
of medium-domain cases and 3.25\% of broad-domain cases. Its overall
median runtime is 75.00 seconds, compared with 63.30 seconds for
Baseline. In tight domains, the medians are 2.03 and 10.14 seconds;
medium and broad domains favor Baseline on this runtime summary. These
medians include budget-limited runs and cannot be read as times to
convergence. The archived analysis supplies the complete status, runtime
and common-cap gap tables.

\subsubsection*{D.1.4 Provenance and numerical
scope}\label{d.1.4-provenance-and-numerical-scope}

The prespecified analysis was reproduced exactly from the 14,400 compact
official records, including the stored contrasts, cell-domain summaries
and descriptive bootstrap intervals. Compact records omit the detailed
iteration histories and witness arrays, so this reproduction checks the
reported statistics and matrix integrity, not every historical enclosure
or witness.

Official results belong to their original implementation. The
supplementary study uses a separate interval-arithmetic version in which
variance is formed inside interval arithmetic throughout the affected
pathways. The known preliminary float-square defect does not arise from
squaring the official noise levels 1 and 3, whose squares are exactly
representable. This observation does not certify the remaining
arithmetic. The supplementary checks are not retroactive validation of
all official runs, and the two studies are not pooled. Differences in
runtime between studies are not treated as controlled hardware
comparisons.

\subsection*{D.2 D/T mechanism study}\label{d.2-dt-mechanism-study}

\subsubsection*{D.2.1 Design and
attainment}\label{d.2.1-design-and-attainment}

The supplementary study separates the count-increment bound (INC, archived as D) and the specialized target bound (TGT, archived as T) in Sections 5 and 6. Its
protocol was fixed after inspection of E-COMP and before the additional
runs. It reuses the stored observations and training numerators for the
first ten replicate indices in each of 12 cells: 120 datasets in total.
Three domains give 360 dataset-domain cases per method. This is a
mechanism study, separate from the original confirmatory analysis.

All methods use the repaired interval arithmetic, the same recomputed
threshold, effort profile, witnesses and subdivision rules. The solver
budget is 3,000 splits, with a 120-second wall-time safety limit and an
endpoint-gap tolerance of 0.5. The wall limit is checked between
iterations and can be exceeded slightly. INC bounds the count exposure increment (Appendix I.1); TGT bounds the target by explicit optimization in the rate coordinate (Appendix I.3). The fourth method removes both components while retaining
the shared profile calculations. The input lock, source manifest and
execution record identify the repaired supplementary
implementation. All four variants retain the composition bound,
including variants that remove INC; composition remains enabled throughout.

\par\medskip\noindent\begin{minipage}{\linewidth}
Table D4. Attainment of the prescribed tolerance. Each method has 360
cases; each domain contains 120 cases.

\begin{tabular}{@{}
  >{\raggedright\arraybackslash}p{(\columnwidth - 14\tabcolsep) * \real{0.2769}}
  >{\raggedright\arraybackslash}p{(\columnwidth - 14\tabcolsep) * \real{0.0538}}
  >{\raggedright\arraybackslash}p{(\columnwidth - 14\tabcolsep) * \real{0.0538}}
  >{\raggedright\arraybackslash}p{(\columnwidth - 14\tabcolsep) * \real{0.1000}}
  >{\raggedright\arraybackslash}p{(\columnwidth - 14\tabcolsep) * \real{0.1077}}
  >{\raggedright\arraybackslash}p{(\columnwidth - 14\tabcolsep) * \real{0.1000}}
  >{\raggedright\arraybackslash}p{(\columnwidth - 14\tabcolsep) * \real{0.1231}}
  >{\raggedright\arraybackslash}p{(\columnwidth - 14\tabcolsep) * \real{0.1846}}@{}}
\toprule\noalign{}
\begin{minipage}[b]{\linewidth}\raggedright
Method
\end{minipage} & \begin{minipage}[b]{\linewidth}\raggedright
\scriptsize INC
\end{minipage} & \begin{minipage}[b]{\linewidth}\raggedright
\scriptsize TGT
\end{minipage} & \begin{minipage}[b]{\linewidth}\raggedright
Tight
\end{minipage} & \begin{minipage}[b]{\linewidth}\raggedright
Medium
\end{minipage} & \begin{minipage}[b]{\linewidth}\raggedright
Broad
\end{minipage} & \begin{minipage}[b]{\linewidth}\raggedright
Total
\end{minipage} & \begin{minipage}[b]{\linewidth}\raggedright
Rate (\%)
\end{minipage} \\
\midrule\noalign{}

Full & On & On & 107 & 38 & 5 & 150 & 41.67 \\
No count increment bound & Off & On & 104 & 35 & 3 & 142 & 39.44 \\
No specialized target bound & On & Off & 100 & 29 & 3 & 132 & 36.67 \\
Both removed & Off & Off & 94 & 24 & 3 & 121 & 33.61 \\
\bottomrule
\end{tabular}
\end{minipage}\par\medskip

The full method attained the tolerance in eight more cases than removal
of INC, 18 more than removal of TGT, and 29 more than removal of both. No
ablated method attained the tolerance in a case where the full method
did not. The corresponding paired attainment differences are 2.22, 5.00
and 8.06 percentage points. Equal cell and domain weighting gives the
same estimates because the design is balanced. The three domains within
a dataset are dependent; the 360 cases comprise only 120 independent datasets.

\subsubsection*{D.2.2 Common-box bounds and component
interaction}\label{d.2.2-common-box-bounds-and-component-interaction}

To examine enclosures separately from adaptive search, a deterministic
common subdivision tree was evaluated through depth four, including all
31 nodes per domain. This gives 11,160 boxes per method. Each profile
evaluation had one warmup and seven timed repetitions with rotated
method order. The timed repetitions measure computational variability
and are not statistical replicates.

\par\medskip\noindent\begin{minipage}{\linewidth}
Table D5. Common-box results. Width reductions compare the full method
with the named ablation on 10,666 pairs where both methods retained the
box. Pruned boxes are not assigned zero width. Profile time is the
median across boxes of the within-box median over seven repetitions.

\begin{tabular}{@{}
  >{\raggedright\arraybackslash}p{(\columnwidth - 6\tabcolsep) * \real{0.2538}}
  >{\raggedright\arraybackslash}p{(\columnwidth - 6\tabcolsep) * \real{0.2462}}
  >{\raggedright\arraybackslash}p{(\columnwidth - 6\tabcolsep) * \real{0.2462}}
  >{\raggedright\arraybackslash}p{(\columnwidth - 6\tabcolsep) * \real{0.2538}}@{}}
\toprule\noalign{}
\begin{minipage}[b]{\linewidth}\raggedright
Method
\end{minipage} & \begin{minipage}[b]{\linewidth}\raggedright
Pruned boxes
\end{minipage} & \begin{minipage}[b]{\linewidth}\raggedright
Median width reduction by full (\%)
\end{minipage} & \begin{minipage}[b]{\linewidth}\raggedright
Median profile time (ms)
\end{minipage} \\
\midrule\noalign{}

Full & 494 & Not applicable & 7.857 \\
No count increment bound & 436 & 0.0516 & 7.109 \\
No specialized target bound & 494 & 3.1571 & 7.449 \\
Both removed & 436 & 3.5860 & 6.713 \\
\bottomrule
\end{tabular}
\end{minipage}\par\medskip

Enabling INC excluded 58 additional common boxes, all in the broad domain.
Enabling TGT left the profile's exclusion test unchanged, consistent with
the equal pruning counts for methods differing only in TGT. Relative to
removal of TGT, the full method produced a narrower target enclosure on
every jointly retained box. Relative to removal of INC, it was narrower on
8,047 boxes and equal within an absolute width tolerance of
\(10^{- 10}\) on 2,619; none was wider under this comparison rule. The
common tree covers only four levels and samples only a subset of possible search boxes.

The conditional attainment gain from INC was \(150 - 142 = 8\) cases with
TGT enabled and \(132 - 121 = 11\) cases with TGT disabled. The gain from TGT
was 18 cases with INC enabled and 21 with INC disabled. On the
attainment-rate scale, the descriptive factorial interaction is

\[\frac{150 - 142 - 132 + 121}{360} = - 0.00833.\]

Both components increase observed attainment in each setting of the
other component. The negative interaction estimate gives no evidence of
positive superadditive synergy. These post-E-COMP comparisons have no
assigned confirmatory significance test.

Two runs of the increment ablation in the medium domain reached the time
limit and remain non-attaining. All other non-attaining runs stopped at
the split budget.

\subsubsection*{D.2.3 Cost and residual
uncertainty}\label{d.2.3-cost-and-residual-uncertainty}

Stronger enclosure calculations also cost more per box. The full profile
had a median evaluation time of 7.857 ms, compared with 6.713 ms when
both components were removed. The median paired solver-time differences,
full minus ablation, were +4.02 seconds for removal of INC, +2.24 seconds
for removal of TGT and +6.79 seconds for removal of both. These
differences were negative in the tight domain and positive in the medium
and broad domains. Consequently, higher attainment under the specified
budgets leaves runtime improvement dependent on the domain.

\par\medskip\noindent\begin{minipage}{\linewidth}
Table D6. Solver cost and residual gaps across all 360 cases per method.
Times include budget-limited runs; paired differences are calculated
within dataset-domain cases and are not differences between marginal
medians.

\begin{tabular}{@{}
  >{\raggedright\arraybackslash}p{(\columnwidth - 6\tabcolsep) * \real{0.2538}}
  >{\raggedright\arraybackslash}p{(\columnwidth - 6\tabcolsep) * \real{0.2462}}
  >{\raggedright\arraybackslash}p{(\columnwidth - 6\tabcolsep) * \real{0.2462}}
  >{\raggedright\arraybackslash}p{(\columnwidth - 6\tabcolsep) * \real{0.2538}}@{}}
\toprule\noalign{}
\begin{minipage}[b]{\linewidth}\raggedright
Method
\end{minipage} & \begin{minipage}[b]{\linewidth}\raggedright
Median time (s)
\end{minipage} & \begin{minipage}[b]{\linewidth}\raggedright
Median maximum endpoint gap
\end{minipage} & \begin{minipage}[b]{\linewidth}\raggedright
Median paired time: full minus method (s)
\end{minipage} \\
\midrule\noalign{}

Full & 74.83 & 1.132 & Not applicable \\
No count increment bound & 71.56 & 1.665 & +4.02 \\
No specialized target bound & 75.18 & 1.688 & +2.24 \\
Both removed & 70.62 & 2.445 & +6.79 \\
\bottomrule
\end{tabular}
\end{minipage}\par\medskip

For the broad domain alone (120 cases), the full method had a median maximum endpoint gap of 56.924117113149734 and attained tolerance in five cases. Table D6 instead pools all 360 cases; Appendix H.2 identifies the record. The full method did not have a smaller final maximum gap in every pair.
Compared with removal of INC, its gap was smaller, equal and larger in
301, nine and 50 cases, respectively; the corresponding counts were 317,
five and 38 for removal of TGT, and 323, six and 31 for removal of both,
using \(10^{- 10}\) as the equality tolerance. Stopping at the first
attainment of tolerance and following different subdivision paths can
affect terminal gaps. These mechanisms have not been separately
attributed for each exceptional pair. Pointwise enclosure comparisons on
shared boxes should therefore be distinguished from universal claims
about terminal solver outputs.

The supplementary experiment was run under Python 3.12.10, NumPy 2.3.5
and mpmath 1.3.0; the recorded platform string was
\texttt{Windows-2025Server-10.0.26100-SP0}. Runtime comparisons in the
supplementary study concern methods evaluated on that machine. They are
not direct hardware-controlled comparisons with the original E-COMP
campaign. The sum of recorded solver times was 21.169 hours, excluding
the common-box stage and other overhead.

\section*{Appendix E. Additional
diagnostics}\label{appendix-e.-additional-diagnostics}

\subsection*{E.1 Development-frontier
diagnostics}\label{e.1-development-frontier-diagnostics}

This diagnostic explains the scale mechanism on two difficult pilot
datasets, 02 and 08. It adds no bounds or search rules to the retained
baseline. Each trajectory saves the active frontier at 200, 400 and 800
splits. Post-search evaluation reproduces all 2,323 stored
post-contraction bounds exactly. Some boxes recur across checkpoints, so
the records are dependent. The comparison concerns fixed work and does
not estimate ten-second runtime performance.

\par\medskip\noindent\begin{minipage}{\linewidth}
Table E1. Complete-frontier diagnostics for the scale-contracted
baseline.

\begin{tabular}{@{}
  >{\raggedright\arraybackslash}p{(\columnwidth - 6\tabcolsep) * \real{0.2538}}
  >{\raggedright\arraybackslash}p{(\columnwidth - 6\tabcolsep) * \real{0.2462}}
  >{\raggedright\arraybackslash}p{(\columnwidth - 6\tabcolsep) * \real{0.2462}}
  >{\raggedright\arraybackslash}p{(\columnwidth - 6\tabcolsep) * \real{0.2538}}@{}}
\toprule\noalign{}
\begin{minipage}[b]{\linewidth}\raggedright
Dataset
\end{minipage} & \begin{minipage}[b]{\linewidth}\raggedright
Splits
\end{minipage} & \begin{minipage}[b]{\linewidth}\raggedright
Global upper bound
\end{minipage} & \begin{minipage}[b]{\linewidth}\raggedright
Leaves with upper bound at least 10
\end{minipage} \\
\midrule\noalign{}

02 & 200 & 31.466 & 131/131 \\
02 & 400 & 21.720 & 267/268 \\
02 & 800 & 15.137 & 500/527 \\
08 & 200 & 36.430 & 201/201 \\
08 & 400 & 25.988 & 389/399 \\
08 & 800 & 19.966 & 744/797 \\
\bottomrule
\end{tabular}
\end{minipage}\par\medskip

Contraction lowers the upper target bound in all 2,323 comparisons on
these retained boxes. At 800 splits, the mean reductions are 20.102 for
dataset 02 and 206.038 for dataset 08. Mean lower scale endpoints rise
from 0.2854 to 0.4958 and from 0.0040 to 0.1407. The boxes come from
searches run with contraction. Re-evaluating them without contraction
isolates a formula effect on that selected frontier; independently evolved solvers and population effects are outside its scope.

Upper bounds and frontier quantiles continue to decrease over the three
checkpoints. Nevertheless, most leaves still have upper bounds above 10.
The independent rectangle used for the target combines a low exposure
factor with a high increment factor that may require opposing
shape-parameter corners. This identifies a specific dependency
relaxation. No certified joint bound recovering that dependence is
evaluated here. Point-center substitutions remain internal, uncertified
sensitivity probes and are excluded from algorithmic performance claims.

\subsection*{E.2 Retrospective inferential
diagnostics}\label{e.2-retrospective-inferential-diagnostics}

These diagnostics were specified after inspecting the computational
results. They reuse the 14,400 stored records without rerunning the
solver and are exploratory. The original split threshold uses
\(\alpha = 0.05\), verified in archived code. The true target is
evaluated from each generating configuration.

\par\medskip\noindent\begin{minipage}{\linewidth}
Table E2. Full-method diagnostics, with 1,200 datasets per domain. The
reference \(R\) uses the generating reduced coordinates. The final
column uses the oracle threshold \(\delta = 0.5R\).

\begin{tabular}{@{}
  >{\raggedright\arraybackslash}p{(\columnwidth - 6\tabcolsep) * \real{0.2538}}
  >{\raggedright\arraybackslash}p{(\columnwidth - 6\tabcolsep) * \real{0.2462}}
  >{\raggedright\arraybackslash}p{(\columnwidth - 6\tabcolsep) * \real{0.2462}}
  >{\raggedright\arraybackslash}p{(\columnwidth - 6\tabcolsep) * \real{0.2538}}@{}}
\toprule\noalign{}
\begin{minipage}[b]{\linewidth}\raggedright
Domain
\end{minipage} & \begin{minipage}[b]{\linewidth}\raggedright
Target covered
\end{minipage} & \begin{minipage}[b]{\linewidth}\raggedright
Median width / R
\end{minipage} & \begin{minipage}[b]{\linewidth}\raggedright
Yes / no / undecided
\end{minipage} \\
\midrule\noalign{}

Tight & 1,199 / 1,200 & 0.445 & 340 / 112 / 748 \\
Medium & 1,200 / 1,200 & 1.350 & 0 / 72 / 1,128 \\
Broad & 1,200 / 1,200 & 5.539 & 0 / 0 / 1,200 \\
\bottomrule
\end{tabular}
\end{minipage}\par\medskip

The observed coverage proportions exceed nominal 95\%. Broad intervals,
however, give no directional answer at the displayed threshold. The
single tight-domain interval missing truth does not give a wrong
directional answer there. Across the retrospective thresholds \(0.1R\),
\(0.5R\) and \(0.9R\), no wrong directional decision was observed for
the full method. These truth-dependent thresholds serve only as
diagnostics.

The likelihood set allows \(\xi\) to vary; the reference interval
\((0,R)\) fixes it at the generating value. Their target images need not
be nested. Accordingly, width divided by \(R\) need not be at most one.
This ratio cannot separate statistical uncertainty from the gap left by
unfinished optimization.

For full versus baseline, attainment discordances are 157 versus zero in
tight domains, 173 versus zero in medium domains, and 36 versus zero in
broad domains. The scale-intersection ablation has zero attainment
discordances with full in each domain. This does not establish that the
intersection is redundant on untested inputs. Complete diagnostics and
paired tables are supplied.

\subsection*{E.3 External feasible-point
diagnostic}\label{e.3-external-feasible-point-diagnostic}

The methodological precedent is likelihood-constrained endpoint
search~\citep{R5} combined with interval verification of
candidate incumbents~\citep{S3}. This diagnostic tests whether
an external local search can strengthen inner endpoint information. Comparison of certified global solvers is outside the diagnostic.

We added a retrospective diagnostic using SciPy 1.17.0
SLSQP~\citep{S6} on the same 240 datasets. It optimizes the two
target endpoints separately in six coordinates, using four starts per
endpoint: the common numerator point and three seeded uniform starts in
normalized coordinates. The scale upper bound comes from the
uncontracted root profile; zero is used only as a continuous limiting
value in the floating-point objective. Accepted witnesses must have
positive scale, lie in the original reduced domain and pass the Arb
likelihood check. Each local run allows 100 iterations, with objective
tolerance \(10^{- 9}\) and a nominal likelihood margin \(10^{- 7}\). The
margin assists candidate generation; only the interval recheck
establishes acceptance. The protocol and complete outputs are archived.

SLSQP reported success in 1,919 of 1,920 local runs. Of all returned
candidates, 1,882 passed the interval feasibility check. Optimizer
success and verified feasibility are therefore reported separately.
Combining the accepted candidates with the common initialization
improved both inner endpoint bounds on all 240 datasets. This establishes feasible-point improvement under the implemented check; global optimality remains unresolved.

To locate a source of residual uncertainty, we combined these witnesses
with the stored 800-split outputs. No outer bound, subdivision
or historical solver result was changed. Table E3 reports this
retrospective augmentation. The additional work was performed separately from the original equal-time S-on/S-off comparison.

\par\medskip\noindent\begin{minipage}{\linewidth}
Table E3. External witness augmentation of stored 800-split results, 240
datasets per arm. Improvements are nonnegative because the original
witnesses are retained. All three improvements exceed \(10^{- 10}\) in
all 240 datasets for each arm.

\begin{tabular}{@{}
  >{\raggedright\arraybackslash}p{(\columnwidth - 8\tabcolsep) * \real{0.2000}}
  >{\raggedright\arraybackslash}p{(\columnwidth - 8\tabcolsep) * \real{0.2000}}
  >{\raggedright\arraybackslash}p{(\columnwidth - 8\tabcolsep) * \real{0.2000}}
  >{\raggedright\arraybackslash}p{(\columnwidth - 8\tabcolsep) * \real{0.2000}}
  >{\raggedright\arraybackslash}p{(\columnwidth - 8\tabcolsep) * \real{0.2000}}@{}}
\toprule\noalign{}
\begin{minipage}[b]{\linewidth}\raggedright
Frozen arm
\end{minipage} & \begin{minipage}[b]{\linewidth}\raggedright
Mean lower-witness improvement
\end{minipage} & \begin{minipage}[b]{\linewidth}\raggedright
Mean upper-witness improvement
\end{minipage} & \begin{minipage}[b]{\linewidth}\raggedright
Mean endpoint-gap reduction
\end{minipage} & \begin{minipage}[b]{\linewidth}\raggedright
Attainment before / after
\end{minipage} \\
\midrule\noalign{}

S-off & 10.608 & 17.604 & 17.595 & 2 / 2 \\
S-on & 10.207 & 13.430 & 13.421 & 2 / 4 \\
\bottomrule
\end{tabular}
\end{minipage}\par\medskip

Improved witnesses reduce the fixed-work gaps, but leave most datasets
above tolerance. Residual uncertainty depends on both the outer
enclosures and the quality of known feasible points. A combined
scale-contraction and external-witness policy would require a new,
locked equal-time evaluation. The present diagnostic neither certifies
the target range with SLSQP nor compares global enclosure efficiency
against an external certified solver.

\section*{Appendix F. Scope of the external optimizer
pilot}\label{appendix-f.-scope-of-the-external-optimizer-pilot}

The archived exploratory pilot uses IbexOpt~\citep{S7} to
minimize the target and its negative under the same mathematical
likelihood constraint. This is distinct from the feasible-point
diagnostic in Appendix E.3. Because the uncontracted scale lower bound
is zero on all 240 archived datasets, simply imposing a positive
numerical floor would change the endpoint problem. The adapter instead
optimizes over \(s \in \left\lbrack 2^{- 10},s^{+} \right\rbrack\) and
unions the result with a sound enclosure over \(0 < s \leq 2^{- 10}\).
The tail enclosure ignores likelihood feasibility and can therefore
remain loose. This comparator is IbexOpt with a conservative tail
wrapper; its scale upper bound and tail calculations reuse the recorded
enclosure implementation, so it is not an independent verification of
that implementation.

The 12-dataset pilot used a nominal five-second budget per arm on a host
not reserved for timing. It confirms adapter execution, but provides no
controlled efficiency comparison. The separate recovered decision round
is incomplete and lacks completed numerical acceptance. Neither is
pooled with the scale-ablation results. The historical development record is separate from the public deposit;
no external-solver ranking is claimed.

The external witness diagnostic was designed after the primary results
were available. It uses fixed iteration allowances on another host and
is descriptive; its runtime cannot be compared with the equal-time campaign. The reused
datasets and shared Arb verifier also preclude treating it as
independent validation of the arithmetic backend. A certified external
optimizer benchmark remains necessary for claims about comparative
global-enclosure efficiency.

\section*{Appendix G. Brooks\_p1 source and observation
mapping}\label{appendix-g.-brooks_p1-source-and-observation-mapping}

The Brooks\_p1 dataset provides a historical case for assessing the
observation requirements of the method. All 12 monthly records in the
supplied CSV, from March 1974 to February 1975, match Table 3.2.2-1 of
\citet[p.~3-10]{R23}. They contain 5,937
software problem reports, 2,657 valid software errors and 10,447.05 CPU
hours in total. The source describes the exclusion of duplicate reports
and other categories when defining valid errors~\citep{R23} (pp.
3-3--3-7). Valid errors are therefore the candidate count variable.
Individual fault identities and detection-to-correction delays cannot be
audited from this aggregate table.

For O2, the monthly valid-error values map to count increments over the
reported observation intervals. This is a correspondence in data format;
the table does not establish independent Poisson increments or adequacy
of the specified mean function. The time origin and any testing before
the reported window would require explicit treatment. Setting an
observed cumulative count to zero at the start of the table does not
establish that no faults had previously been detected. If calendar
months are treated as equal unit intervals, that convention must also be
stated.

Under the assumed Poisson model, independent binomial thinning with
probability one half would produce the training and validation count
arrays required by the split-likelihood construction. An earlier/later
temporal split serves a different purpose. Neither operation has been
applied to this dataset.

For O3, the monthly CPU hours can be accumulated into a candidate effort
series at the monthly endpoints. However, the table supplies no known
measurement-error variances or evidence for unit calibration gain, zero
offset, mutually independent Gaussian errors and conditional
independence from the counts. Even independent errors in period
exposures would generally become correlated after accumulation. The
resulting cumulative readings cannot therefore be treated as O3
observations without additional justification.

Brooks and Motley also question whether CPU time adequately represents
effort spent on error detection for Project 1~\citep{R23} (p.
3-24). CPU usage should not be equated with staff time or total testing
resources. The saturating effort curve assumed here would need
assessment: its rate decreases for positive gamma, while the recorded
monthly exposures fluctuate. Those fluctuations alone neither establish
the curve nor identify its measurement-error model.

Conditioning on recorded CPU exposure as an observed clock would require
an explicit reformulation of the model and parameterization. It would
not directly test the Gaussian scale profiling or scale-strip
contraction used here. Assigning assumed noise variances would define a
sensitivity analysis, while adding artificial measurement noise would
define a semi-synthetic experiment.

If CPU hours were justified as the physical effort unit, the target
would describe the expected additional number of valid errors for a
fixed additional CPU allocation, assuming the exposure--response
relationship continues to apply. An enclosure of that expectation is not
a prediction interval for the realized count or a release-safety
guarantee. No solver evaluation has been performed on Brooks\_p1. This
assessment documents the available observations and the missing
measurement evidence; it makes no claim about empirical coverage,
enclosure tightness or computational performance.

\section*{Appendix H. Reproducibility archive
map}\label{appendix-h.-reproducibility-archive-map}

The archived data and code for the experiments and threshold analysis are identified by the version 1.1 record at
\url{https://doi.org/10.5281/zenodo.25510037}. The four numbered ZIP files share the root \texttt{PaperB\_Reproducibility\_v1.0}. The top-level README gives assembly and checksum instructions.
\texttt{EVIDENCE\_INDEX.csv} maps studies to paths and \texttt{FILE\_MANIFEST.json} lists the data files. The fifth ZIP, \texttt{ESM\_2.zip}, contains the snapshots, grid and scripts for Appendix J.5. Online Resource 2 gives replay instructions.

The numbered files distinguish E-COMP, D/T and the independent scale
ablation. The scale release contains the archived solver, generator,
common-box and fixed-work records; the equal-time return contains 288
paired histories. Their numerical scopes are specified in Appendix C.
The public evidence index identifies the retained study records.

\subsection*{H.1 Historical documents and evidence
locators}\label{h.1-bundled-document-and-evidence-locators}

The historical Reproducibility Supplement contained Sections S2
(endpoint-gap arithmetic), S3 (source correspondence), S8
(identification and decision arguments) and S9 (study audit).
The historical Computational Theory document contained the
general-schedule profiling and measurement-precision calculations
cited in Appendix B.1. These names identify historical documents;
current reproduction uses the version 1.1 deposit cited above.
Appendix I.4 supplies the ideal-mean identification proof directly.
The older version is unnecessary for computational replay.

For \citet{R9}, the source is Proposition S4.2, pp. 17--18, and the projection argument on p. 17 of the archived supplement to the companion paper~\citep{S8}.

The following paths are relative to \texttt{reference/} in the combined record.

Trace\_Evidence/v017/: source files and execution lock of the recorded
fixed-work release. Trace\_Evidence/v019/: recorded technical checks,
edge checks and source\_trace from a subsequent audit package.
Trace\_Evidence/v018/integration\_audit.json: the recorded equal-time
integration audit. Trace\_Manifest.json gives source aliases, member paths and
SHA256 checksums, including the current source copies; no solver or
historical test was executed for this editorial revision.

Table\_Evidence\_Map.csv maps the empirical tables and Figure 3 to exact
archived analysis members and their unchanged copies in
Evidence\_Summaries. Reproduction\_Manifest.json records each extracted
member, any nested archive chain and its SHA256.
The version 1.1 DOI above is the cited archive identifier. The editorial evidence
under \texttt{reference/} is accompanied by the experimental inputs,
archived results and analysis scripts in the other deposit directories.
The deposit preserves the evidence records, not all internal solver states.

\subsection*{H.2 Evidence locators for the descriptive additions}

The Control ZIP contains the following paths relative to
\texttt{PaperB\_Reproducibility\_v1.0/Clean\_Environment\_Audit/}.
For the relative gaps, use
\path{timed_replayed/verified_timed_paired_long.csv}
and \path{diagnostics_replayed/truth_targets.json}.
Select \texttt{repeat=0} and \texttt{horizon=120}; match each row's
\texttt{cell} to generating \texttt{D} and \texttt{R}. Divide
\texttt{gap} by each denominator separately. There are 480 rows, 240
datasets with two arms each. Group by configuration and arm (noise levels
pooled) and take medians of the ratios. The overall row pools all 240
ratios per arm. The mean of the within-dataset differences in
\(G/D^{*}\) gives the paired relative reduction. The generating
parameters in Table D1 give the effort capacities and ratios.

For the D/T broad-domain full-method median, open
\path{dt_replayed.json}; select \texttt{by\_domain/broad/improved}
entry, field \texttt{maxgap\_median} (56.924117113149734), with
\texttt{n=120} and five tolerance outcomes.

\section*{Appendix I. Supporting enclosure formulas and
proofs}\label{appendix-i.-supporting-enclosure-formulas-and-proofs}

These formulas and proofs support the main algorithm. Lemma numbering
follows the main article.

\subsection*{I.1 Exposure-increment bound (Lemma
2)}\label{i.1-exposure-increment-bound-lemma-2}

\textbf{Lemma 2 (increment bound).} On a rectangular domain with
\(z \geq 0\), \(v > 0\), and positive \(a,d,\rho\), the exposure
increment satisfies

\[\Delta\left( z^{-},v^{-};a^{-},d^{-},\rho^{+} \right) \leq \Delta(z,v;a,d,\rho)\]

and

\[\Delta(z,v;a,d,\rho) \leq \Delta\left( z^{+},v^{+};a^{+},d^{+},\rho^{-} \right).\]

\textbf{Proof.} Differentiating \(E\) with respect to its first argument
gives

\[\Delta(z,v;a,d,\rho) = \int_{0}^{v}\frac{a}{1 + \rho e^{- d(z + u)}}\, du.\]

The integrand is positive, increasing in \(a\) and \(z\), and decreasing
in \(\rho\). Its derivative with respect to \(d\) is

\[\frac{a\rho(z + u)e^{- d(z + u)}}{\left( 1 + \rho e^{- d(z + u)} \right)^{2}} \geq 0.\]

Increasing \(v\) adds an integral of a positive function. Consequently,
the minimum and maximum over the rectangular domain occur at the stated
opposing corners. Any dependencies between the arguments can only reduce
the admissible set relative to that rectangle, so the enclosure remains
valid when the arguments come from the same parameter vector. This
establishes both inequalities.

The code evaluates the increment using the equivalent expression

\[\Delta = \frac{a}{d}\log\left( 1 + \frac{e^{dv} - 1}{1 + \rho e^{- dz}} \right).\]

It evaluates this expression at the corners in Lemma 2. The increment
ablation instead uses its natural interval extension in the count
calculation. Other endpoint enclosures remain active. In particular,
\(h_{\gamma}(t)\) decreases in \(\gamma\), since its derivative is
\(- \int_{0}^{t}ue^{- \gamma u}\, du\). The increment
\(v_{i} = \int_{t_{i - 1}}^{t_{i}}e^{- \gamma u}\, du\) also decreases
in \(\gamma\). These clock enclosures are shared by the four D/T
variants in Appendix D.2.

\subsection*{I.2 Box scale profiles and implementation
versions}\label{i.2-box-scale-profiles-and-implementation-versions}

The D/T implementation specializes the profile in Section 4.2 to two
observation times. Write \(h = h_{\gamma}(\tau)\) and
\(\chi = 1 + e^{- \gamma\tau}\). For validation observations
\(Z_{1},Z_{2}\) with common variance \(\sigma^{2}\), the identity
\(h_{\gamma}(2\tau) = h\chi\) gives

\[J = \frac{h^{2}\left( 1 + \chi^{2} \right)}{\sigma^{2}},\quad\quad\widehat{s} = \frac{Z_{1} + \chi Z_{2}}{h\left( 1 + \chi^{2} \right)},\]

\[\ell_{z}^{*} = - \frac{\left( Z_{2} - \chi Z_{1} \right)^{2}}{2\sigma^{2}\left( 1 + \chi^{2} \right)}.\]

Completing the square yields
\(\ell_{z}(\xi,s) = \ell_{z}^{*}(\xi) - J(\xi)\left( s - \widehat{s}(\xi) \right)^{2}/2\).
Here \(\widehat{s}\) is unconstrained and need not be positive. All four
D/T variants in Appendix D.2 use the same effort profile, including
intersections with the original weighted-least-squares enclosures of
\(J\) and \(\widehat{s}\).

The S-on/S-off campaign uses a different interval expression in
arb\_backend\_v06\_frozen.py, function effort. It sums the squared clock
values divided by the common variance to enclose J, and divides the
corresponding weighted clock--observation sum by J to enclose the
unconstrained scale estimate. It computes the residual sum of squares
from the sum of squared pairwise clock--observation determinants,
divided by the fourth power of the noise standard deviation and then by
J. The effort log-likelihood maximum is minus one half of that residual.
These are the same real coefficients as in Section 4.2. Their interval
evaluation differs from the two-time formulas and intersections used by
D/T; identical box bounds are not implied. Both scale-ablation arms use
this same Arb profile. The recorded campaign evaluates two effort
observations; this algebraic correspondence adds no general-schedule
experiment.

Let \(B = \ell_{y} + \ell_{z}^{*}\), and let the exact likelihood
threshold \(b\) belong to \(\left\lbrack b^{-},b^{+} \right\rbrack\). A
box with \(B^{+} < b^{-}\) cannot contain a feasible point. Otherwise,
provided \(J^{-} > 0\), every feasible scale belongs to

\[\left\lbrack s^{-},s^{+} \right\rbrack = \left\lbrack \max\{ 0,{\widehat{s}}^{-} - r_{prof}\},{\widehat{s}}^{+} + r_{prof} \right\rbrack,\quad\quad r_{prof} = \sqrt{\frac{2\left( B^{+} - b^{-} \right)}{J^{-}}}.\]

This follows from
\(J\left( s - \widehat{s} \right)^{2}/2 \leq B - b \leq B^{+} - b^{-}\)
and \(J \geq J^{-}\). If \(s^{+} \leq 0\), no positive feasible scale
exists. These are exclusion tests. Passing them leaves feasibility unresolved. The interval combines bounds taken over \(X\); it may be
wider than the union of the exact scale sections in Section 4.2. In
particular, a zero lower bound need not mean that feasible scales
approach zero.

\subsection*{I.3 Target enclosure (Lemma
3)}\label{i.3-target-enclosure-lemma-3}

Set \(H = E\left( h_{\gamma}(T);1,d,\rho \right)\) and
\(V = \Delta\left( h_{\gamma}(T),\eta/s;1,d,\rho \right)\). Then

\[D_{\eta} = Kf(a,H,V),\quad\quad f(a,H,V) = e^{- aH}\left( 1 - e^{- aV} \right).\]

\textbf{Lemma 3 (target bound).} Suppose
\(0 < K^{-} \leq K \leq K^{+} < \infty\),
\(0 < a^{-} \leq a \leq a^{+} < \infty\),
\(0 < H^{-} \leq H \leq H^{+}\), and
\(0 < V^{-} \leq V \leq V^{+} < \infty\), with \(H^{+} < \infty\). A
valid lower bound is

\[L = K^{-}\min\{ f\left( a^{-},H^{+},V^{-} \right),f\left( a^{+},H^{+},V^{-} \right)\}.\]

Define the candidate set

\[\mathcal{A} = \{ a^{-},a^{+}\} \cup \left( \left\{ \frac{\log\left( 1 + V^{+}/H^{-} \right)}{V^{+}} \right\} \cap \left\lbrack a^{-},a^{+} \right\rbrack \right).\]

A valid upper bound is

\[U = K^{+}\max_{a \in \mathcal{A}}f\left( a,H^{-},V^{+} \right).\]

\textbf{Proof.} For \(a,H,V > 0\), \(f\) decreases with \(H\) and
increases with \(V\). Hence replacing \(H,V\) by \(H^{+},V^{-}\) gives a
pointwise lower bound, and replacing them by \(H^{-},V^{+}\) gives a
pointwise upper bound. For fixed \(H,V\),

\[\frac{\partial f}{\partial a} = e^{- aH}\left\lbrack (H + V)e^{- aV} - H \right\rbrack.\]

The bracketed expression decreases strictly with \(a\) and vanishes at
\(a^{*} = \log(1 + V/H)/V\). Thus \(f\) increases up to \(a^{*}\) and
decreases thereafter. Its minimum on a closed interval occurs at an
endpoint, while its maximum occurs at an endpoint or at \(a^{*}\) if
admissible. Positivity permits multiplication by \(K^{-}\) for the lower
bound and \(K^{+}\) for the upper bound. Relaxing dependencies among
\(K,a,H,V\) preserves enclosure, completing the proof.

These are exact extrema over the independent rectangle in \((K,a,H,V)\).
That rectangle contains the dependent target image, so its extrema
enclose the original target. Equality would require jointly attainable
optimizing coordinates; Lemma 3 needs no such assumption. The implementation
evaluates an interval containing the critical point and includes that
interval when it overlaps the admissible range of \(a\). If an enclosure
has \(H^{-} = 0\), then \(f\left( a,0,V^{+} \right) = 1 - e^{- aV^{+}}\)
is increasing in \(a\), so the upper endpoint \(a^{+}\) suffices without
dividing by \(H^{-}\). Numerical extreme cases that fail to produce
finite enclosures are outside the verified operating range.

\subsection*{I.4 Completeness of the scale orbit}

Suppose two strictly positive physical parameter tuples with the same
known \(p\), physical units and time origin give the same ideal mean
on a nonempty open time interval. All model functions are real
analytic on positive arguments, so equality extends to all \(t>0\).
Let \(m_\infty=F_\xi(1/\gamma)\). Since \(F_\xi'(1/\gamma)>0\) and
\(1/\gamma-h_\gamma(t)=\exp(-\gamma t)/\gamma\),
Taylor expansion at \(1/\gamma\) gives
\[
m_\infty-m(t)=\frac{F_\xi'(1/\gamma)}{\gamma}\exp(-\gamma t)
+O(\exp(-2\gamma t)).
\]
The positive leading coefficient yields
\[
\gamma=-\lim_{t\to\infty}\frac{1}{t}\log(m_\infty-m(t)).
\]
Thus \(\gamma\) is shared. The invertible clock on \(t>0\) gives
equality of the two exposure-response means \(F(z)\) for
\(0<z<1/\gamma\); analyticity extends equality to every \(z>0\).
Because \(a,d>0\), integrated exposure tends to infinity as
\(z\to\infty\), so \(K=\lim_{z\to\infty}F(z)\). Recover
\(E(z)=-\log(1-F(z)/K)\) on \(z>0\). Now
\[
E'(z)=\frac{a}{1+\rho\exp(-dz)},\qquad
a=\lim_{z\to\infty}E'(z),\qquad
\log\left(\frac{a}{E'(z)}-1\right)=\log\rho-dz.
\]
The slope and intercept uniquely determine \(d\) and \(\rho\).
Hence all five reduced coordinates coincide.
For any two scales \(s,s'>0\), write \(\kappa=s'/s\).
Equality of the reduced coordinates implies \(A'=A\), \(c'=c/\kappa\),
\(r'=r/\kappa\), and unchanged \(\rho,\gamma\). Conversely this
transformation preserves the reduced coordinates and count law.
This proves orbit completeness. The analytic argument establishes
structural uniqueness, without a finite-sample stability guarantee.
\(\square\)

\section*{Appendix J. Additional inference and execution
details}\label{appendix-j.-additional-inference-and-execution-details}

\subsection*{J.1 Directional inference
rule}\label{j.1-directional-inference-rule}

The directional rule is stated in Section 8.7 of the main article.

The illustration in Section 8.7 uses dataset
low\_counts\_sigma1.0-r003, repeat 0, from the archived equal-time
return. The 120-second snapshots contain outer endpoints
{[}0.031399083789506205, 51.85786893607688{]} for S-off and
{[}0.031399083789506205, 49.66958845393346{]} for S-on. Their maximum
endpoint gaps are 17.431290188716357 and 15.243009706572929,
respectively. Rounding the lower endpoint down to 0.031 and the upper
endpoints up to 51.858 and 49.670 preserves enclosure. The threshold of
50 and this example were selected retrospectively; no new
directional-error or operational-effectiveness estimate is claimed. The
record is low\_counts\_sigma1.0-r003-repeat0.json in
work\_v017/results/timed/ of the equal-time return;
Readability\_Example\_Trace.json records its hash and source fields.

\subsection*{J.2 Proof-to-code implementation
details}\label{j.2-proof-to-code-implementation-details}

In \texttt{scale\_profile.py}, Proposition 1 maps to three operations:
evaluating residuals on \(\lbrack 0,c\rbrack\), rejecting only a
strictly negative upper likelihood margin, and intersecting the old
target upper bound with the bound at the accepted cutoff. Sound squaring
must include zero when the residual interval crosses zero. The
whole-strip check and eight trials implement the rule in Section 5.4.

In search.py, both children are evaluated before the parent is replaced.
Failed evaluation raises an exception; a normal budget stop retains the
frontier. Budgets are checked after completed iterations, and root
evaluation completes even at zero budget. Timed runs continue after
tolerance attainment.\texttt{}

The contract covers recorded binary64 inputs as exact dyadics, 128-bit
Arb evaluation and outward exports. General decimal schedules and
unrestricted nonfinite inputs remain outside the checked scope. Source
review and finite tests support selected paths. The horizon-gap audit
verifies conservative subtraction of recorded endpoints, without
validating every likelihood evaluation.

\subsection*{J.3 Scale-ablation design and analysis
locks}\label{j.3-scale-ablation-design-and-analysis-locks}

The configurations are Central, Low counts, High counts, Slow clock,
Fast clock and Large rho. Effort-noise standard deviations are 1 and 3.
The generating scale is 2, the horizon is 10 and additional effort is 5.
Count-bin boundaries are 0, 1.25, \ldots, 10. Effort is observed at 2.5,
5, 7.5 and 10: observations one and three train the model; two and four
validate it. Counts are thinned independently with probability one half.
The inferential level is 0.05. The broad search box, ordered as in
Section 3.1, is

\[X_{broad} = \lbrack 80,500\rbrack \times \lbrack 0.15,0.9\rbrack \times \lbrack 0.2,1.4\rbrack \times \lbrack 0.5,8\rbrack \times \lbrack 0.03,0.35\rbrack.\]

Design, execution code, seeds and inputs were hashed before data
generation. Estimands and the resampling seed were fixed in advance.
Analysis code was hashed after generation began but before result
inspection. Dataset-level paired bootstrap analysis uses 10,000
stratified samples with equal weights for the 12
cells~\citep{R22}. Secondary intervals are approximate and lack
simultaneous coverage.

\subsection*{J.4 Timing, termination and cell
diagnostics}\label{j.4-timing-termination-and-cell-diagnostics}

The equal-time campaign has 240 primary pairs and two extra repeats for
datasets 000 and 001 in each cell: 288 pairs and 576 calls. Each arm
receives 120 seconds. Outcomes at 10, 30 and 120 seconds use the last
completed state within the horizon. The clock includes runner
preparation and search, excluding process startup, module construction
and serialization. Later states cannot improve a horizon outcome.
Maximum stopping overshoot was 0.211 seconds.

Runs were sequential on an Azure Standard D4s\_v4 virtual machine: Intel
Xeon Platinum 8272CL, four logical CPUs and 16 GB RAM. OpenBLAS and
OpenMP used one thread. Arm order followed the prespecified SHA256 rule.
Appendix C gives software versions and the timing audit.

All 288 pair records are present, with no execution errors and no
missing horizon outcomes. Of the 576 arms, 572 stop at the wall-time
horizon and four stop at the floating-point subdivision floor, where no
interior midpoint can be represented. The latter are both arms of two
primary datasets, with terminal gaps approximately
\(6.12 \times 10^{- 9}\) and \(2.41 \times 10^{- 6}\). They already
satisfy the tolerance; their last completed state is used at subsequent
horizons. A precision-floor stop is not itself evidence that an
arbitrary unresolved optimization problem has been solved. The primary
contrast is defined in Section 8.3 of the main article.

S-on spends more time profiling and completes fewer subdivisions. These
summaries combine direct cost with changes in visited boxes and witness
calls. In high-count cells, mean gap reductions are \ensuremath{-}3.255 and \ensuremath{-}1.314 at
noise levels 1 and 3; S-on is worse on 15/20 and 16/20 datasets. In the
fast-clock cell at noise level 3, it is worse on 12/20 despite a
positive mean reduction of 3.978. A switching rule remains unevaluated.

For each of the 24 repeated datasets, the sign of the paired 120-second
gap difference is unchanged across three runs. Repeats measure
within-dataset computational variation and are excluded from the bootstrap sample. Near-equal terminal runtimes reflect the common budget; they are
not speedup measurements.

\subsection*{J.5 Retrospective threshold-decision
analysis}\label{j.5-retrospective-threshold-decision-analysis}

This analysis supports Section 8.8 of the main article. It was specified
after the primary and secondary results were known. The threshold grid
was recorded before any decision was counted: absolute thresholds 10,
25, 50 and 100 expected faults, and relative thresholds 0.5, 1.5, 2 and
3 times the generating target. No solver was run. The inputs are the
outer intervals in \texttt{results/timed\_paired\_long.csv} and the
witness ranges in the horizon snapshots of the 240 repeat-0 records in
\texttt{results/timed/} of the equal-time return.

The replay first reproduced the published equal-time summaries: medians
50.103 and 33.810, mean paired reduction 17.271, better/equal/worse
186/2/52 at 120 seconds, and attainment 5 and 5. Outer endpoints in the
snapshots agree exactly with the long table, and the stored gaps conservatively bound the endpoint differences. The archived replay script checks these differences using exact rational representations
of the saved binary64 endpoints; an earlier approximate-equality check
used tolerance \(10^{-9}\).

The generating target was computed from the configurations of Table D1
with scale 2, horizon 10 and additional effort 5 (Appendix J.3). All 720
outer intervals per arm (240 datasets, three horizons) contain it. For
each threshold \(\delta\), an outer interval \(\lbrack L,U\rbrack\) gives
``yes'' if \(L \geq \delta\) and ``no'' if \(U < \delta\). An undecided
case has witness-confirmed ambiguity if \(I^{-} < \delta \leq I^{+}\), where \(I^{-}\) is
the smallest upper bound and \(I^{+}\) the largest lower bound among
verified witnesses. Then two verified feasible points have target values
below and at or above \(\delta\). Other undecided cases have no established cause from these witnesses;
they are labelled other unresolved.

\begin{table}[htbp]
\caption*{Table J1. Threshold decisions by horizon (240 datasets). Columns give
counts of ``no'', witness-confirmed ambiguity (WCA), and other unresolved
outcomes (Other). All 238 directional decisions were ``no'' and agreed with the generating target.}
\centering
\begin{tabular}{@{}rrcccccc@{}}
\toprule
 & & \multicolumn{3}{c}{S-off} & \multicolumn{3}{c}{S-on} \\
\cmidrule(lr){3-5}\cmidrule(lr){6-8}
\(\delta\) & Time (s) & No & WCA & Other & No & WCA & Other \\
\midrule
10 & 10 & 0 & 126 & 114 & 0 & 123 & 117 \\
10 & 30 & 0 & 140 & 100 & 0 & 142 & 98 \\
10 & 120 & 1 & 159 & 80 & 0 & 162 & 78 \\
25 & 10 & 0 & 197 & 43 & 0 & 192 & 48 \\
25 & 30 & 1 & 212 & 27 & 1 & 211 & 28 \\
25 & 120 & 3 & 218 & 19 & 2 & 220 & 18 \\
50 & 10 & 1 & 199 & 40 & 1 & 198 & 41 \\
50 & 30 & 3 & 206 & 31 & 3 & 204 & 33 \\
50 & 120 & 7 & 211 & 22 & 9 & 210 & 21 \\
100 & 10 & 19 & 159 & 62 & 22 & 162 & 56 \\
100 & 30 & 32 & 165 & 43 & 38 & 166 & 36 \\
100 & 120 & 47 & 170 & 23 & 48 & 170 & 22 \\
\bottomrule
\end{tabular}
\end{table}

Across all 48 combinations of threshold, horizon and arm, there were
no ``yes'' decisions. The observed agreement therefore concerns only
``no'' decisions and supplies no empirical estimate of the accuracy of
``yes'' decisions. The counts reuse the same 240 datasets across arms,
horizons and thresholds.

For the relative thresholds, every outcome at 120 seconds is undecided in
both arms. The witness-confirmed/other-unresolved counts (S-off and S-on) are, by
factor, 0.5: 126/114 and 132/108; 1.5: 221/19 and 219/21; 2.0: 231/9 and 229/11; 3.0: 214/26 and 212/28. Truth-based thresholds are diagnostic only.

At 120 seconds the lower outer endpoint is below one expected fault in
225 of 240 datasets in each arm, while the median smallest witness upper
bound is about 6.4. This identifies a loose lower outer endpoint, but does not establish the
cause of every unresolved case. The strip test directly tightens the
upper target bound. The decision-analysis ZIP includes the original
scripts and grid, the original CSV files, and a portable reconstruction
checked against the archived horizon states. The original scripts use
local paths and import the supplied \texttt{truth.py}; the portable
script reconstructs the generating target from Table D1 with the fixed
scale, horizon and additional effort above. It uses stored records without running a solver or
re-evaluate witness feasibility. The grid file records a retrospective
analysis; it is not evidence of prospective registration. Appendix H locates these files in the combined archive.

\setlength{\bibsep}{3pt}


{\small\color{ink}\textbf{ONLINE RESOURCE 2}\hfill Author preprint}\par
{\color{ink}\hrule}
\medskip
{\LARGE\bfseries Reproducing the threshold decisions\par}
\textit{Bounding the expected number of faults revealed by further testing effort: likelihood-based enclosures for an NHPP reliability growth model}\par
{\small Quyet-Thang Huynh and Ngoc-Toan Nguyen\\
School of Information and Communication Technology, Hanoi University of Science
and Technology, Hanoi, Vietnam\\
Correspondence: \href{mailto:thang.huynhquyet@hust.edu.vn}{thang.huynhquyet@hust.edu.vn}\\
\emph{Author preprint}\par}
\hd{1. Download the decision files}
\textbf{Reproducibility data and code for likelihood-based enclosures and threshold decisions in NHPP software reliability growth}\\
\url{https://doi.org/10.5281/zenodo.25510037}

Save \texttt{ESM\_2.zip}, \texttt{README.md} and \texttt{SHA256SUMS.txt} in one empty directory. Follow the top-level README to verify both downloads against the checksum file. Extract the ZIP with its directory structure intact. Verify the 20 entries in the separate checksum file inside \texttt{Online\_Resource\_2/}.

\hd{2. Replay the analysis}
Use Python 3.11 or later with the standard library. From the download directory, run the commands below. The output directory must be new.
{\small\begin{verbatim}
cd Online_Resource_2
python -B replay_decisions.py --snapshots reference/snapshots.csv --out results
\end{verbatim}}
On Windows, use \texttt{py -3.11} in place of \texttt{python} if needed. No solver run is required.
\hd{3. Check the results against Table 7 and Table J1}
Compare \texttt{decision\_counts.csv}, \texttt{summary.json} and \texttt{verification.json} in \texttt{results/} with the corresponding files in \texttt{reference/}. The verification report should show 32 matched rows, 240 primary pairs and 1,440 snapshots. The same datasets appear in both arms at 10, 30 and 120 seconds.

For Table 7, select the absolute thresholds at 120 seconds. With contraction enabled and a threshold of 50 expected faults, the counts are 0 yes, 9 no and 231 undecided. Witnesses confirm ambiguity in 210 of the 231 undecided cases. The cause remains unresolved in the other 21. Across the full grid, only ``no'' decisions were observed among directional outcomes. Accuracy for ``yes'' decisions cannot be assessed.
\hd{Source and scope}
The EqualTime ZIP in the same record contains the original paired histories. The compact replay uses saved states. It does not independently certify witness feasibility or reproduce execution times. See Appendix J.5 of Online Resource 1 for the retrospective design.